\documentclass[11pt]{amsart}
\usepackage{fullpage}
\usepackage{stmaryrd}
\usepackage{amsmath, amssymb,booktabs}
\usepackage{enumitem}
\usepackage{tikz}
\usepackage{pgfplots}
\pgfplotsset{compat=1.15}
\usepackage{mathrsfs}
\usetikzlibrary{arrows}
\usetikzlibrary{decorations.pathmorphing}
\usetikzlibrary{calc}
\usetikzlibrary{decorations.pathreplacing}
\usetikzlibrary{matrix,positioning,shapes.geometric,calc}
\usepackage{color}
\usepackage{listings}
\usepackage{xcolor}
\usepackage{bm}
\usepackage[boxed,linesnumbered]{algorithm2e}
\usepackage{multicol}
\usepackage{mathtools}
\usepackage{comment}
\usepackage{cryptocode}
\createpseudocodeblock{pcb}{center, boxed}{}{}{} 
\createprocedureblock{procb}{center, boxed}{}{}{}
\usepackage{microtype}
\usepackage{thmtools}

\let\origdotlessi\i

\newtheorem{theorem}{Theorem}
\newtheorem{lemma}{Lemma}
\newtheorem{proposition}{Proposition}

\theoremstyle{definition}
\newtheorem{definition}{Definition}
\theoremstyle{remark}

\newcommand{\indicatrice}[1]{\mathbf{1}_{\{#1\}}}

\newcommand{\somme}[2]{\overset{#2}{\underset{#1}{\sum}}}
\newcommand{\sautligne}[1]{\vspace{#1\baselineskip}}
\newcommand{\nn}{\mathbb{N}}

\newcommand{\prob}{\mathbb{P}}
\newcommand{\GF}[1]{\mathbb{F}_{#1}}
\newcommand{\aupif}{\overset{\$}{\leftarrow}}
\newcommand{\gp}[1]{\left( #1 \right)}
\newcommand{\interent}[1]{\llbracket #1 \rrbracket}

\newcommand{\binomial}[2]{\genfrac{(}{)}{0pt}{}{#1}{#2}}
\newcommand{\C}{\mathcal{C}}

\newcommand{\ff}{\mathbb{F}_2}
\newcommand{\ffx}{\ff[X]}
\newcommand{\para}[1]{\noindent\textbf{#1}}

\newcommand{\scal}[2]{\langle #1, #2 \rangle}

\newcommand{\te}{t_{\bm E}}
\newcommand{\tf}{t_{\bm F}}

\newcommand{\ft}{\bm F^{\top}}
\newcommand{\E}{\mathbb{E}}

\usepackage{graphicx}

\title{Practical code-based cryptosystems with a search-to-decision reduction}
\author{Felix Frelot}
\author{Philippe Gaborit}
\address{XLIM, Université de Limoges, France}
\email{\{felix.frelot,philippe.gaborit\}@unilim.fr}
\author{Gilles Z\'emor}
\address{Institut de Mathématiques de Bordeaux, UMR 5251 and Institut Universitaire de France, Université de Bordeaux, France}
\email{zemor@math.u-bordeaux.fr}

\begin{document}

\begin{abstract}
    Search-to-decision reductions guarantee that the decisional problems underlying IND-CPA security are as hard as the search problems targeted by attacks. Alekhnovich's cryptosystem, whose security relies solely on decoding random linear codes, enjoys such a reduction, but its known variants require more than 15MB for public key plus ciphertext. Structured schemes such as HQC are compact but lose this reduction with their current parameters. We show that both settings can benefit from it at a reasonable cost. First, we introduce Square-Noise, an Alekhnovich-like scheme with a search-to-decision reduction and a provable decryption failure rate, obtained through a concatenated Reed-Muller/Reed-Solomon code whose structure is instrumental in the analysis. At NIST level 1, its public key plus ciphertext is 578kB, about twice that of Classic McEliece. Second, building on recent work of Bombar, Couvreur and Debris-Alazard, we propose HQC parameters with a search-to-decision reduction, at a cost of only a few percent at NIST level 5.
\end{abstract}

\maketitle

\section{Introduction}

\para{Two paradigms for code-based encryption.} Code-based cryptography dates
back to McEliece's 1978 cryptosystem~\cite{mceliece}. In the McEliece paradigm,
the secret key is an efficiently decodable code (originally a binary Goppa code)
and the public key is a disguised description of this code. Security relies on
two assumptions: the hardness of decoding a random linear code, and the
indistinguishability of the disguised code from a random one. The second
assumption depends on the family of codes used to instantiate the scheme and is
not a standard coding-theoretic problem. Several families proposed to reduce key
sizes were indeed broken by structural attacks, for instance generalised
Reed--Solomon codes~\cite{GRSattack}, alternant and Goppa codes with non-trivial
automorphism groups~\cite{folding}, or quasi-cyclic codes of even
dimension~\cite{squaring}. Classic McEliece~\cite{ClassicMcEliece} has resisted
more than forty years of cryptanalysis. However, distinguishers for high-rate
Goppa codes~\cite{FGOPT11} and more recent structural
results~\cite{CMT23,syzygy,Ghoshal}, show that this second
assumption is still an active research topic. BIKE~\cite{BIKE} also follows the
McEliece paradigm: its secret key is a sparse quasi-cyclic parity-check matrix
(QC-MDPC), and its public key is a dense description of the same code. The
hidden structure is no longer algebraic but only combinatorial (the sparsity of
the parity-check matrix), and recovering it amounts to finding a basis of low-weight codewords in a quasi-cyclic code. 
The scheme nevertheless still relies on hiding a decodable code.

\para{Alekhnovich's cryptosystem and its variants.} In 2003,
Alekhnovich~\cite{Alekhnovich} proposed a cryptosystem built on the opposite
principle: no code is hidden. The public key consists of a random linear code
together with a noisy codeword of this code, and the secret is the noise itself. Security is shown to rely solely on the hardness of decoding random linear codes, a problem that is NP-hard in the worst case~\cite{NP} and has been studied for decades~\cite{Prange,Stern,BJMM}. The original scheme encrypts a single bit: a $0$ is encrypted as a noisy codeword of a code related to the public key and a $1$ as a uniformly random vector. 
Decryption therefore succeeds with probability only slightly above $1/2$, and many repetitions are needed to reach a meaningful failure rate. Regev's encryption scheme~\cite{regev}, originally stated over $\mathbb{Z}_q$ but directly transposable to $\mathbb{F}_2$, gives a better trade-off: the public key is a noisy codeword $\bm y=\bm x\bm A+\bm e$, a bit $b$ is masked by $\langle\bm y,\bm f\rangle$ for a low-weight vector $\bm f$, and decryption is correct as soon as $\scal{\bm e}{\bm f}=0$. 
Damgård and Park~\cite{park} built upon this idea to study Alekhnovich-style
code-based encryption schemes with improved rates, whose security relies solely
on decoding random linear codes, equivalently solving the LPN problem. However, 
they concluded that, in its unstructured form, these schemes are not
competitive, as public keys and ciphertexts are already very large at the 80-bit
security level. 
Duc and Vaudenay proposed HELEN~\cite{Helen}, a scheme very much in the spirit
of Alekhnovich with optimised concrete parameters and IND-CCA security through
the Fujisaki--Okamoto transform. Its security, however, relies on LPN together
with a decisional minimum-distance problem, and therefore not only on the hardness of decoding random codes. 
Ben-Sasson et al.~\cite{BBDIR16} studied the general class of such ``noisy linear encoding'' schemes and the limits on their efficiency. 
These ideas lead to two natural multi-bit variants \cite{park}, (see
also~\cite{Zemor24}), which we follow in Section~\ref{Alekhnovich}. A message is encoded with a public, efficiently decodable code $\C_0$, and either the ciphertext (\emph{Alekhnovich 1} variant) or the public key (\emph{Alekhnovich 2} variant) consists of many syndromes (or noisy codewords), while the other part consists of a single noisy codeword (or syndrome). In both variants, decryption amounts to decoding $\bm c+\bm e\bm F^{\top}$ (or $\bm c+\bm f\bm E^{\top}$) with $\C_0$. Since each coordinate of the error is the inner product of two low-weight vectors, the error has low weight and decoding succeeds with high probability. However, sizes grow linearly with the number of noisy codewords, so the large component dominates the total size: with our optimised parameters (Section~\ref{Balanced Alekhnovich}), both variants require more than $15$MB for public key plus ciphertext at NIST security level~1.

HQC \cite{brevet}, \cite{HQC2018}, \cite{HQC2022}, \cite{HQC} followed a different path by relying on quasi-cyclic codes, a structure first proposed to shorten keys in code-based cryptography \cite{shortkey}. HQC is as an El Gamal version of a noisy Diffie-Hellman protocol based on Hamming metric, it was the first post-quantum noisy Diffie-Hellman protocol and was proposed in 2010 \cite{brevet}.
This way of doing code-based encryption is reminiscent of ring-LWE encryption
\cite{LPR10}, however, besides using different metrics, the security proofs
differ significantly, and HQC requires carefully choosing a public efficiently
decodable auxiliary code for decryption.
In its actual form \cite{HQC2022}, the auxiliary decoding code is a concatenated Reed–Muller/Reed–Solomon code which is public, no code is hidden, and the quasi-cyclic structure of the random code yields keys and ciphertexts of a few kilobytes. HQC was selected by NIST for standardisation in 2025. The price to pay is that its security relies on the quasi-cyclic syndrome decoding problem (QCSD) rather than on decoding random linear codes.

\para{Search and decision.} The IND-CPA security proofs of Alekhnovich-like
schemes, of HQC, and of every scheme in this paper reduce to \emph{decisional}
problems: distinguishing noisy codewords (or syndromes) from uniformly random
vectors. Attacks, on the other hand, target the \emph{search} problem of
recovering the error. For random linear codes the two versions are polynomially
equivalent: Fischer and Stern~\cite{FischerStern} gave a search-to-decision
reduction for syndrome decoding, building on the Goldreich--Levin
theorem~\cite{GoldreichLevin}. Similar results hold in the LPN
literature~\cite{BFKL,ACPS} and for LWE~\cite{regev}. No such equivalence is known in general for QCSD, used in HQC and BIKE: the security of these schemes thus rests on a decisional assumption whose relation to the search problem is not established. Recently, Bombar, Couvreur and Debris-Alazard~\cite{BC22,BC23} (see also~\cite{quasiabelian}) showed that such a reduction exists for quasi-cyclic codes when the polynomial $X^n-1$ splits into many small factors over $\mathbb{F}_2$, provided many samples are available.

\para{Our approach: Square-Noise.} We introduce Square-Noise, a cryptosystem in which both the public key and the ciphertext consist of many noisy codewords (respectively syndromes) of the same random linear code: the public key is $\bm Y=\bm X\bm A+\bm E$ with $N_1$ rows, the ciphertext contains $\bm A\bm F^{\top}$ with $N_2$ columns, and the message is encoded in an $N_1\times N_2$ grid. The Alekhnovich 1 and Alekhnovich 2 variants are the extreme cases $N_1=1$ and $N_2=1$. Square-Noise keeps their main benefit: IND-CPA security reduces, with a loss of $N_1+N_2$ hybrid steps, to the decisional decoding and syndrome decoding problems for random codes, which themselves reduce to their search versions. Our parameters take into account the multi-target setting (Decoding One Out of Many~\cite{doom}) induced by the $N_1$ and $N_2$ samples. Balancing the two components ($N_1\approx N_2$) reduces the total size by a factor of order $\sqrt{N_1N_2}$: our best level-1 parameter set has public key plus ciphertext of $578$kB. This is about $25$ times smaller than previous Alekhnovich-like schemes and about twice the size of Classic McEliece.

This construction is a code-based analogue of the step that leads from Regev's scheme to the matrix variants of Lindner and Peikert~\cite{LindnerPeikert} and to FrodoKEM~\cite{Frodo}, where secrets and errors are $\bar n\times\bar m$ matrices with $\bar n=\bar m$ to balance key and ciphertext sizes. As for lattices, the unstructured version is much larger than its structured counterparts (HQC here, Kyber for lattices). In return, its security relies only on unstructured problems.
A significant difference with the lattice-based schemes of \cite{LindnerPeikert} and \cite{Frodo} is the need to introduce an auxiliary error-correcting code to deal with the matrix noise and the subsequent need to study its behaviour under an atypical probability distribution.

\para{The decryption failure rate.} The price to pay for balancing is the structure of the noise. Decryption must now decode an error matrix $\bm L=\bm E\bm F^{\top}$ whose entries are inner products of low-weight rows. Every row and every column of $\bm L$ is made of independent entries, but entries forming a $2\times2$ square are not: two rows of $\bm E$ are tested against the same columns of $\bm F$, and the random overlaps between these columns correlate the four entries. Bounding the decryption failure rate (DFR) is not a side issue. To turn an IND-CPA scheme into an IND-CCA KEM through the Fujisaki--Okamoto transform~\cite{FJtransform,HHK}, the DFR must be provably very small. HQC~\cite{HQC} faces a similar issue and handles it by modelling the error coordinates as independent, an assumption supported by simulations but not proven (see~\cite{DFRHQC} for a recent study of the error weight distribution in quasi-cyclic codes). In Square-Noise this model cannot simply be assumed: the correlations could be positive in the tail of the distribution, where decoding failures occur, so the independence model is not even guaranteed to be pessimistic.

Note that the same type of error appears in FrodoKEM, but there each coordinate is decoded separately, so a union bound over coordinates is enough and dependencies play no role. Here, the decoder of $\C_0$ works on blocks, and it is the joint distribution of the coordinates within a block that matters.

To obtain a fully proven bound, we instantiate $\C_0$ with a concatenated Reed-Muller/Reed--Solomon code, as in HQC, laid out so that each inner Reed-Muller codeword is aligned with a row of $\bm L$. Each row of $\bm L$ then consists of independent Bernoulli entries, since the rows of $\bm F$ are independently sampled with fixed weight. However, different rows of $\bm L$ are not jointly independent, as they may involve overlapping supports of the rows of $\bm E$. In other words, dependency only kick in at the outer decoding level. We believe this technique for handling noise that is not coordinate-wise independent may be of independent interest for other schemes with product-type errors.

\para{A search-to-decision reduction for HQC.} We also show that the results of~\cite{BC22,BC23} can be applied to HQC at a moderate cost. The current HQC parameters take $n$ prime with $2$ primitive modulo $n$, so that $X^n-1$ has only two irreducible factors; in this case the order $f=\mathrm{ord}_n(2)$ equals $n-1$ and the reduction, whose cost grows as $2^f$, is void. Choosing instead a slightly larger $n$ with small $f$, while keeping the weights and the decoding code unchanged, gives HQC parameters with a search-to-decision reduction, at a cost of $7\%$ to $32\%$ on the public key and $3.5\%$ to $16\%$ on the ciphertext, the smallest overhead being at NIST level~5. We stress that this reduction should be seen as a theoretical safeguard: the splitting of $X^n-1$ that it requires is precisely the structure that current HQC parameters avoid, and a similar structure was exploited by Guo, Johansson and Löndahl~\cite{reducible} against an instance of the Ring-LPN-based protocol Lapin~\cite{Lapin}. We are not aware of an attack applying to HQC with the parameters we propose, but this question deserves further study.

\para{Contributions.} Our contributions are threefold.
\begin{itemize}
    \item We introduce Square-Noise, a code-based encryption scheme whose IND-CPA security relies only on the hardness of decoding random linear codes, with a search-to-decision reduction, and whose public key plus ciphertext size is $578$kB at NIST level~1. This is about $25$ times smaller than previous Alekhnovich-like schemes and about twice the size of Classic McEliece. Square-Noise is thus a conservative alternative for settings where one does not want to rely on hidden structured codes or on quasi-cyclic structure.
    \item We give a fully proven bound on the DFR of Square-Noise instantiated with an aligned concatenated Reed--Muller/Reed--Solomon code, without any independence assumption on the error coordinates.
    \item We give HQC parameters that benefit from the search-to-decision reduction of~\cite{BC22,BC23}, at a cost of a few percent at level~5 and up to $32\%$ on the public key at level~1, and discuss its limits.
\end{itemize}

\para{Organisation of the paper.} Section~\ref{Preliminaries} introduces notation, coding-theory background and the hard problems used throughout the paper. Section~\ref{Alekhnovich} describes the original Alekhnovich cryptosystem and its classical variants. Section~\ref{Balanced Alekhnovich} presents the Square-Noise scheme together with concrete parameters. Section~\ref{security analysis} proves the reduction from IND-CPA security to the decisional decoding problems and the search-to-decision reduction, reviews the known attacks. Section~\ref{DFR} explains why bounding the DFR of Square-Noise is difficult and gives a fully proven bound for the aligned concatenated Reed--Muller/Reed--Solomon instantiation. Finally, section~\ref{HQCred} gives HQC parameters with search-to-decision reduction.

\section{Preliminaries} \label{Preliminaries}

\subsection{Notation}
We use the following notation throughout the paper.

The cardinality of a set $E$ is denoted by $|E|$.

Vectors are denoted by bold lower case letters and the set of vectors of length
$n$ is denoted by $\ff^n$. Matrices are denoted by bold uppercase letters, the
set of matrices with $k$ rows and $n$ columns is denoted $\ff^{k \times n}$. Vectors are seen as elements of $\ff^{1 \times n}$.

Given $\bm u, \bm v \in \ff^{n}$, we define $\scal{\cdot}{\cdot}$ as the canonical scalar product
$$
    \scal{\bm u}{\bm v} = \bm u \bm v^{\top}
$$
where $\bm v^{\top}$ is the transpose of $\bm v$ when seen as an element of $\ff^{1 \times n}$.

For $t,n \in \nn$ with $t \leq n$, the set $\mathcal{S}_{n,t} \subset \ff^n$ is the set of vectors of Hamming weight exactly $t$.
\subsection{Error correcting codes}

\begin{definition}[Support and Hamming weight]
    Given a vector $\bm v \in \ff^n$, the support of $\bm v$ is defined as $supp(\bm v) = \{i, \; v_i \not = 0\}$ and the Hamming weight of $\bm v$ denoted $w$ is defined as $w(\bm v) = |supp(\bm v)|$.
\end{definition}

\begin{definition}[Linear code]
    A linear code $\C$ of dimension $k$ and length $n$ over $\ff$ is a linear subspace of $\ff^n$ of dimension $k$. A matrix $\bm G \in \ff^{k \times n}$ is said to be a generator matrix of $\C$ if its rows form a basis of $\C$.
\end{definition}

\begin{definition}[Dual code]
    Given a linear code $\C$, its dual code $\C^{\perp}$ is the orthogonal complement of $\C$ for the canonical scalar product
    $$
        \C^{\perp} = \{\bm y, \; \forall \bm x \in \C \; \langle \bm x, \bm y \rangle = 0 \}.
    $$ Generator matrices of $\C^{\perp}$ are called parity check matrices of $\C$.
\end{definition}

Let  $\bm e \in \mathcal{S}_{n,t}$ with $t \ll n$, $\mathcal C$ a linear code of length $n$ and $\bm H$ a parity check matrix of $\mathcal C$, for any $\bm c \in \mathcal C$, the vector $\bm c + \bm e$ is called a noisy codeword of $\mathcal C$ whereas $\bm H \bm e^{\top}$ is called a syndrome.

\subsection{Hard problems in coding theory}

In this section, we introduce the hard problems relevant for the schemes discussed in the paper.

\begin{definition}[Decoding problem (search version)]
    Given three integers $n,k,t$, an instance of the decoding problem, denoted $DP(n,k,t)$, is the data of $(\bm A, \bm m \bm A + \bm e)$ where $\bm A \aupif \ff^{k \times n}$, $\bm m$ is an element of $\ff^k$ and $\bm e \in \ff^{n}$ is a random vector of weight $t$ (i.e $\bm e \aupif \mathcal S_{n,t}$). A solution to such an instance is the data of $\bm e$.
\end{definition}

\begin{definition}[Syndrome decoding problem (search version)]
    Given three integers $n,k,t$, an instance of the syndrome decoding problem, denoted $SDP(n,k,t)$, is the data of $(\bm H, \bm H \bm e^{\top})$ where $\bm H \aupif \ff^{(n-k) \times n}$ and $\bm e \in \ff^{n}$ is of weight $t$ (i.e $\bm e \in \mathcal S_{n,t}$). A solution to such an instance is the data of $\bm e$.
\end{definition}

Both problems also exist in their decisional versions.

\begin{definition}[Decoding problem (decisional version)]
    Given three integers $n,k,t$, the decisional decoding problem, denoted $DDP(n,k,t)$, consists of distinguishing the two following distributions:
    \begin{itemize}
        \item $\mathcal{D}_0 : (\bm A, \bm m \bm A + \bm e)$ where $\bm A \aupif \ff^{k \times n}$, $\bm m \aupif \ff^k$ and $\bm e \aupif \mathcal S_{n,t}$;
        \item $\mathcal{D}_1 : (\bm A, \bm y)$ where $\bm A \aupif \ff^{k \times n}$ and $\bm y \aupif \ff^{n}$.
    \end{itemize}
    Given a sample drawn from $\mathcal{D}_b$ for an unknown $b \in \{0,1\}$, a solution to such an instance is the data of $b$.
\end{definition}

\begin{definition}[Syndrome decoding problem (decisional version)]
    Given three integers $n,k,t$, the decisional syndrome decoding problem, denoted $DSDP(n,k,t)$, consists of distinguishing the two following distributions:
    \begin{itemize}
        \item $\mathcal{D}_0 : (\bm H, \bm H \bm e^{\top})$ where $\bm H \aupif \ff^{(n-k) \times n}$ and $\bm e \aupif \mathcal S_{n,t}$;
        \item $\mathcal{D}_1 : (\bm H, \bm s^{\top})$ where $\bm H \aupif \ff^{(n-k) \times n}$ and $\bm s \aupif \ff^{n-k}$.
    \end{itemize}
    Given a sample drawn from $\mathcal{D}_b$ for an unknown $b \in \{0,1\}$, a solution to of such an instance is the data of $b$.
\end{definition}

\para{Remark. } The decoding and syndrome decoding problem are actually equivalent in their search and decisional versions. However, we keep distinct names for readability.

\section{The Alekhnovich encryption scheme and its classical variations} \label{Alekhnovich}

\subsection{Original Alekhnovich encryption scheme}
The original Alekhnovich cryptosystem is designed to encrypt a single bit $\bm b \in \ff$.

\sautligne{1}

\para{Key generation} Alice draws a random $k \times n$ matrix $\bm A$, a random $\bm x \in \ff^k$ and $\bm e \in \ff^n$ of weight $t$ and computes
$$
    \bm y = \bm x \bm A  + \bm e
$$
Alice sends the public key $(\bm A, \bm y)$ to Bob and keeps $\bm e$ as the secret key.

Let $\bm A'$ be the matrix obtained by appending the extra row $\bm y$ to $\bm A$, and let $\mathcal C$ be the dual of the code generated by $\bm A'$.  \\

\para{Encryption}
To encrypt his bit $b \in \ff$,
\begin{enumerate}
    \item if $b = 0$, Bob draws $\bm c \aupif  \mathcal C$ and $\bm  f \in \ff^n$ of weight $t$ and sends
          $$
              enc(b) =  \bm c + \bm f
          $$
    \item if $b = 1$, Bob draws $\bm u \aupif \ff^n$ and sends
          $$
              enc(b) = \bm u
          $$
\end{enumerate}

\para{Decryption} To decrypt $enc(b)$, Alice computes $b' = \langle \bm e , enc(b) \rangle = \bm e enc(b)^{\top}$ and declares $b$ to be equal to $b'$. Indeed, since $\bm e$ lies in the code generated by $\bm A'$, if $b = 0$ we have
\begin{align}
    \bm e \, enc(b)^{\top} & =  \bm e (\bm c^{\top} + \bm f^{\top}) \\
                           & = \bm e \bm f^{\top}
\end{align}
since both $\bm e$ and $\bm f$ are low-weight vectors, the result $b'$ is more likely to be $0$ than $1$. \\
On the other hand, if $b = 1$, since $enc(b) = \bm u$ is a uniformly random vector, the result $b'$ is as likely to be equal to $1$ as $0$. Hence, the scheme is correct with a probability slightly higher than $\frac{1}{2}$.

\sautligne{1}

The correctness of this first scheme is rather poor, especially when the encrypted message bit is $b = 1$. In order to reach a specific failure rate upper bound, one can simply send encryptions of $b$ an appropriate number of times, making the whole scheme even heavier.

\para{Remark. } The public matrix $\bm A$ can be given to Bob by only transmitting the small seed Alice used to generate $\bm A$. Hence, the significant part of the public key is due to the vector $\bm y$. This remains true for all the following schemes.

\subsection{Regev-like variant}\label{sec:RegevLike}

\para{Key generation.} Alice draws a random $k \times n$ matrix $\bm A$, a random $\bm x \in \ff^k$ and $\bm e \in \ff^n$ of weight $t$ and computes
$$
    \bm y = \bm x \bm A  + \bm e
$$
Alice sends the public key $(\bm A, \bm y)$ to Bob and keeps $\bm x$ as the secret key.

\para{Encryption.} To encrypt his bit $b \in \ff$, Bob draws $\bm f \aupif \ff^n$ of weight $t'$, computes
\begin{center}
    $\bm u^{\top} = \bm A \bm f^{\top}$ \quad $c_2 = b + \scal{\bm y}{\bm f}$
\end{center}
and outputs $enc(b) = (\bm u, c_2)$.

\para{Decryption.} To retrieve $b$ from $enc(b)$, Alice computes
\begin{align}
    b' & = c_2 + \scal{\bm x}{\bm u}                                                       \\
       & = b + \scal{\bm y}{\bm f} + \scal{\bm x}{\bm f \bm A^{\top}}                      \\
       & = b + \scal{\bm x \bm A}{\bm f} + \scal{\bm e}{\bm f} + \scal{\bm x \bm A}{\bm f} \\
       & = b + \scal{\bm e}{\bm f}
\end{align}
and outputs $b'$. The scheme is correct if and only if $\scal{\bm e}{\bm f} =
0$, which is very likely to happen if $t,t'$ are small enough ($\ll n^{1/2}$ in practice).

\sautligne{1}

This second version features a much more manageable failure rate, making the whole scheme more efficient while still relying on the fact that the scalar product of two low-weight vectors is more likely to be $0$ than $1$. Starting from this variation, one can derive multi-bit encryption schemes with different possible trade-offs.

\subsection{Multi-bit encryption schemes}

In order to extend the aforementioned scheme to $K$-bit messages, we introduce $\mathcal{C}_0$, an efficiently decodable code of length $N$ and dimension $K$. We assume that $\mathcal{C}_0$ is publicly known to both parties; hence, it does not need to be transmitted.

\subsection{First Alekhnovich variant}

In this first variation, Alice only outputs a single noisy codeword as the
public key while the ciphertext outputs many syndromes. It really consists
of repeating many times the scheme of Section~\ref{sec:RegevLike} and involving
the auxiliary code $\mathcal{C}_0$ to minimize the decryption failure rate.

\sautligne{1}

\para{Key Generation.} Alice draws $\bm A \aupif \ff^{k \times n}, \bm x \aupif \ff^k$ and $\bm e \aupif \mathcal{S}_{n,\te}$ (a random vector of $\ff^n$ of weight $\te$), she computes
$$
    \bm y = \bm x \bm A + \bm e
$$
and outputs $(\bm A, \bm y)$ as the public key while keeping $\bm x$ as her secret key.

\sautligne{1}

\para{Encryption.} Bob computes $\bm c \in \ff^N$ as the encoding of his message $\bm m \in \ff^K$ in $\mathcal{C}_0$. Then, Bob draws $\bm F \aupif \mathcal{S}_{n,\tf}^N$, i.e.\ a matrix in $\ff^{N \times n}$ where each row of $\bm F$ is independently drawn as a random weight $\tf$ vector. Finally, he outputs $(\bm U, \bm v)$ with
\begin{center}
    $\bm U = \bm A \bm F^{\top}$ \quad $\bm v = \bm c + \bm y \bm F^{\top}$
\end{center}

\sautligne{1}

\para{Decryption.} To decrypt, Alice computes
\begin{align}
    \bm c' = \bm v + \bm x \bm U & = \bm c + (\bm x \bm A + \bm e)\bm F^{\top} + \bm x \bm A \bm F^{\top}             \\
                                 & = \bm c + \bm x \bm A \bm F^{\top} + \bm e \bm F^{\top} + \bm x \bm A \bm F^{\top} \\
                                 & = \bm c + \bm e \bm F^{\top}
\end{align}

and runs the decoding algorithm of $\mathcal{C}_0$ on $\bm c'$. Since each coordinate of $\bm e \bm F^{\top}$ is the result of the scalar product between two low-weight vectors ($\bm e$ and a row of $\bm F$), the resulting vector $\bm e \bm F^{\top}$ is of relatively small weight. For well-chosen parameters, the decoding algorithm of $\mathcal{C}_0$ succeeds and returns $\bm c$, from which $\bm m$ can easily be deduced.

For the rest of the paper, this version will be called \emph{Alekhnovich 1}.

\subsection{Second Alekhnovich variant}

In this second variation, Alice outputs many noisy codewords as the public key while the ciphertext consists of a single syndrome (together with the masked message).

\sautligne{1}

\para{Key Generation.} Alice draws $\bm A \aupif \ff^{k \times n}, \bm X \aupif \ff^{N \times k}$ and $\bm E \aupif \mathcal{S}_{n,\te}^N$, i.e.\ a matrix in $\ff^{N \times n}$ where each row of $\bm E$ is independently drawn as a random weight $\te$ vector, she computes
$$
    \bm Y = \bm X \bm A + \bm E
$$
and outputs $(\bm A, \bm Y)$ as the public key while keeping $\bm X$ as her secret key.

\sautligne{1}

\para{Encryption.} Bob computes $\bm c \in \ff^N$ as the encoding of his message $\bm m \in \ff^K$ in $\mathcal{C}_0$. Then, Bob draws $\bm f \aupif \mathcal{S}_{n,\tf}$ (a random vector of $\ff^{n}$ of weight $\tf$) and outputs $(\bm u, \bm v) \in \ff^k \times \ff^N$ with
\begin{center}
    $\bm u^{\top} = \bm A \bm f^{\top}$ \quad $\bm v^{\top} = \bm c^{\top} + \bm Y \bm f^{\top}$
\end{center}

\sautligne{1}

\para{Decryption.} To decrypt, Alice computes $\bm c' \in \ff^N$ given by
\begin{align}
    {\bm c'}^{\top} = \bm v^{\top} + \bm X \bm u^{\top} & = \bm c^{\top} + (\bm X \bm A + \bm E)\bm f^{\top} + \bm X \bm A \bm f^{\top}             \\
                                                        & = \bm c^{\top} + \bm X \bm A \bm f^{\top} + \bm E \bm f^{\top} + \bm X \bm A \bm f^{\top} \\
                                                        & = \bm c^{\top} + \bm E \bm f^{\top}
\end{align}
(equivalently, $\bm c' = \bm v + \bm u \bm X^{\top} = \bm c + \bm f \bm E^{\top}$), and runs the decoding algorithm of $\mathcal{C}_0$ on $\bm c'$. Since each coordinate of $\bm f \bm E^{\top}$ is the result of the scalar product between two low-weight vectors ($\bm f$ and a row of $\bm E$), the resulting vector $\bm f \bm E^{\top}$ is of relatively small weight. For well-chosen parameters, the decoding algorithm of $\mathcal{C}_0$ succeeds and returns $\bm c$, from which $\bm m$ can easily be deduced.

For the rest of the paper, this version will be called \emph{Alekhnovich 2}.

\section{Square-Noise encryption scheme} \label{Balanced Alekhnovich}

In this section, we present a new version of the Alekhnovich cryptosystems that closes the gap between the two aforementioned versions. In the Square-Noise scheme, both the public key and the ciphertext consist of several noisy codewords/syndromes, offering new possible trade-offs. In particular, choosing both the number of noisy codewords/syndromes for public key and ciphertext to be of the same order beats the previous versions in terms of public key + ciphertext size by more than an order of magnitude.

\subsection{Description of the Square-Noise scheme}

In this third variation, Alice outputs many noisy codewords as the public key while the ciphertext consists of many syndromes. Taking $N_1, N_2 \approx \sqrt{N}$ balances the sizes of the public key and of the ciphertext. Suppose here that $N_1,N_2$ are chosen such that $N_1N_2 = N$.

\sautligne{1}

\para{Key Generation.} Alice draws $\bm A \aupif \ff^{k \times n}, \bm X \aupif \ff^{N_1 \times k}, \bm E \aupif \ff^{N_1 \times n}$ where each row of $\bm E$ is independently drawn as a random weight $\te$ vector, she computes
$$
    \bm Y = \bm X \bm A + \bm E
$$
and outputs $(\bm A, \bm Y)$ as the public key while keeping $\bm X$ as her secret key.

\sautligne{1}

\para{Encryption.} Bob computes $\bm c$ as the encoding of his message $\bm m \in \ff^K$ in $\mathcal{C}_0$ and rearranges the coordinates on an $N_1 \times N_2$ 2-d grid to obtain $\bm C$. Then, Bob draws $\bm F \aupif \mathcal{S}_{n,\tf}^{N_2}$. Finally, he outputs $(\bm U, \bm V)$ with
\begin{center}
    $\bm U = \bm A \bm F^{\top}$ \quad $\bm V = \bm C + \bm Y \bm F^{\top}$
\end{center}

\sautligne{1}

\para{Decryption.} To decrypt, Alice computes
\begin{align}
    \bm C' = \bm V + \bm X \bm U & = \bm C + (\bm X \bm A + \bm E)\bm F^{\top} + \bm X \bm A \bm F^{\top}             \\
                                 & = \bm C + \bm X \bm A \bm F^{\top} + \bm E \bm F^{\top} + \bm X \bm A \bm F^{\top} \\
                                 & = \bm C + \bm E \bm F^{\top}
\end{align}
and runs the decoding algorithm of $\mathcal{C}_0$ on $\bm C'$. Since each coordinate of $\bm E \ft$ is the result of the scalar product between two low weight vectors (a row of $\bm E$ and a row of $\bm F$), the resulting matrix $\bm E \ft$ is of relatively small weight. For well chosen parameters, the decoding algorithm of $\mathcal{C}_0$ succeeds and returns $\bm C$, $\bm m$ can then easily be deduced.

\sautligne{1}

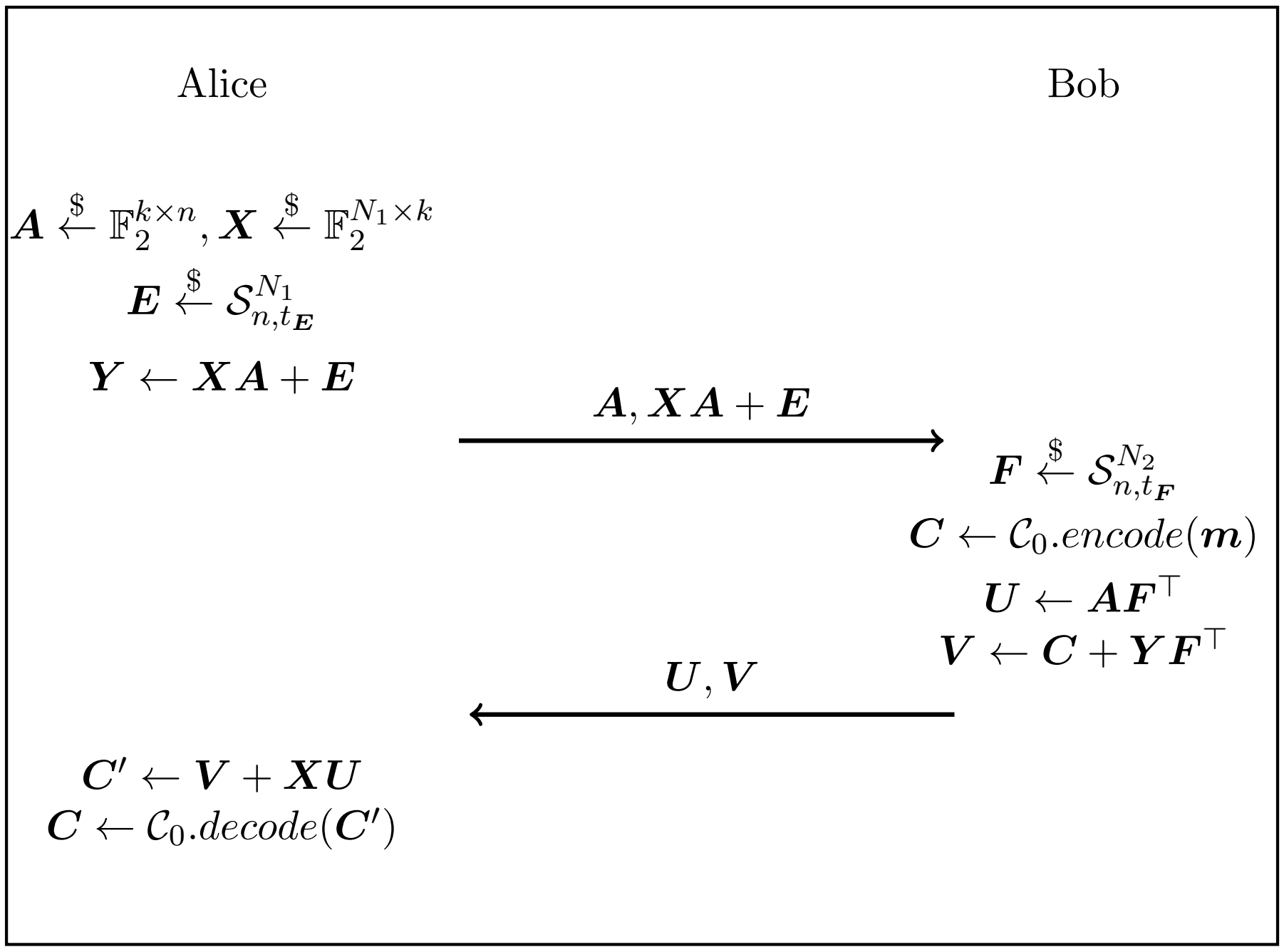
\begin{figure}
    \centering
    \begin{tikzpicture}
        \draw[thick] (-7,0.7) rectangle (4.8,-8);
        \node (A) at (-5,0) {Alice};
        \node (B) at (3,0) {Bob};
        \node (h0) at ([yshift = -1cm]A.south) {$\bm A \aupif \ff^{k \times n}, \bm X \aupif \ff^{N_1 \times k}$};
        \node (h1) at ([yshift = -0.3cm]h0.south) {$\bm E \aupif \mathcal S_{n,\te}^{N_1}$};
        \node (Y) at ([yshift = -0.3cm]h1.south) {$\bm Y \leftarrow \bm X \bm A  + \bm E$};

        \draw[very thick,->] ([yshift = -0.3cm,xshift = 2.2cm] Y.south) -- ++(4.5,0) node[above,midway] {$\bm A, \bm X \bm A + \bm E$};

        \node (e) at ([yshift = -3.3cm]B.south) {$\bm F \aupif \mathcal{S}_{n,\tf}^{N_2}$};
        \node (r) at ([yshift = -0.2cm]e.south) {$\bm C \leftarrow \mathcal{C}_0.encode(\bm m)$};
        \node (s) at ([yshift = -0.2cm]r.south) {$\bm U \leftarrow \bm A \bm F^{\top}$};
        \node (c) at ([yshift = -0.2cm]s.south) {$\bm V \leftarrow \bm C + \bm Y \bm F^{\top}$};

        \draw[very thick,->] ([yshift = -0.3cm,xshift = -1.2cm]c.south) -- ++(-4.5,0) node[above,midway] {$\bm U, \bm V $};

        \node (res) at ([yshift = -3.4cm]Y.south) {$\bm C' \leftarrow \bm V + \bm X \bm U$};
        \node (dec) at ([yshift = -0.2cm]res.south) {$\bm C \leftarrow \mathcal{C}_0.decode(\bm C')$};
    \end{tikzpicture}
    \caption{Informal description of the Square-Noise scheme}
\end{figure}

\para{Remark. } As said in the begining of this part, this Square-Noise scheme performs best in terms of sizes when $N_1,N_2$ are chosen such that $N_1 \simeq N_2 \simeq \sqrt{N}$. Since $N_1,N_2$ are conditionned on the fact that $N_1 N_2 = N$, this is possible only if $N$ admits divisors of such size. If it is not the case, one can simply add an arbitrary number of zeros at the end of $\mathcal C_0$ in order to reach an appropriate length without strongly altering $\mathcal C_0$.

\subsection{Benefits of the Square-Noise scheme}

This new encryption scheme naturally appears as a unified version of the schemes presented in the last section. The case $N_1 = 1$ corresponds to the \emph{Alekhnovich 1} case whereas $N_2 = 1$ is the Alekhnovich 2 case. This generalisation comes with a much wider range of possible tradeoffs.

\para{Balancing key and ciphertext sizes. } As said earlier, the cases where $N_1 \simeq N_2 \simeq \sqrt{N}$ are naturally very interesting setups as they balance both ciphertext and key sizes. Since the size of the public key is of order $N_1(n-k)$ (or $N_1 n$ before compression, see Section~\ref{Instantiation}) whereas the ciphertext size is of order $N_2 k$, the sum of the two is lowered when both $N_1$ and $N_2$ are of the same order. Hence, these balanced versions appear optimal in terms of size, the gain is of order $\simeq \sqrt{N}$, resulting in a factor $30$ between the best balanced parameters and the best "large key/small ciphertext" parameters.

\subsection{Instantiations and parameters} \label{Instantiation}

To instantiate every version of the Alekhnovich encryption scheme, we choose $\mathcal C_0$ as a concatenated repeated Reed-Muller/Reed-Solomon code, as it is done in HQC. As far as we know, this choice of $\mathcal C_0$ resulted in the best parameters in every versions.
Concatenated codes are particularly well suited to correcting randomly distributed errors.

These instantiations resulted in the parameters given in table~\ref{level1} for level-1 NIST security requirement. Some important points can be noted in the table. The security level is aligned with the one of HQC, see \ref{attacks}for details.\\

\begin{table}[h]  \centering
    \begin{tabular}{|l|c|c|c|}
        \hline
                            & Alekhnovich 1      & Alekhnovich 2      & Square-Noise   \\
        \hline
        $n$                 & $74\,000$            & $101\,000$           & $56\,540$        \\
        \hline
        $k$                 & $29\,600 $           & $60\,600$            & $11\,308$        \\
        \hline
        $\te$               & $179 $               & $104$                & $396$            \\
        \hline
        $\tf$               & $105$                & $200$                & $57$             \\
        \hline
        $N_1,N_2$ &  $(1,4\,352)$ & $(3\, 584,1 )$ & $(38,256)$ \\
        \hline
        $N$                 & $4\,352 $            & $3\,584$             & $9\,728 $        \\
        \hline
        Public key (kB)     & $5.6 $               & $18\,099.2 $         & $214.9$          \\
        \hline
        Ciphertext (kB)     & $16\,102.9$          & $8.0$                & $363.1$          \\
        \hline
        \textbf{Total (kB)} & \textbf{16\,108.5} & \textbf{18\,107.3} & \textbf{578.0} \\
        \hline
    \end{tabular}
    \caption{Parameters for level-1 security}
    \label{level1}
\end{table}

Unlike HQC, length of $\mathcal C_0$ is not tied to $n$ the length of the public code $\bm A$. Hence it is possible to decode much smaller vectors, $N = 3000$ to $10000$ versus $N \simeq 18000$ in HQC.
As said earlier, one can see that the best Square-Noise parameters beats the other versions by a factor $\simeq 25$ in terms of sizes. \\
The parameters of Square-Noise for security level 3 and 5 are given in table~\ref{level 3 and 5} and a size comparison with others unstructured schemes on different metric is given in table~\ref{comparison}. 

\begin{table}[h]\centering
    \begin{tabular}{| l | c | c |}
        \hline
                            & Level 3           & Level 5           \\
        \hline
        DFR  ($log_2$)      & $ -160$           & $ -190$           \\
        \hline
        $n$                 & 118\,865          & 201\,770          \\
        \hline
        $k$                 & 27\,339           & 50\,442           \\
        \hline
        $\te$               & 516               & 618               \\
        \hline
        $\tf$               & 94                & 130               \\
        \hline
        $N$                 & 13\,312           & 15\,872           \\
        \hline
        Public key (kB)     & 595.0             & 1\,172.8          \\
        \hline
        Ciphertext (kB)     & 876.5             & 1\,616.1          \\
        \hline
        \textbf{Total (kB)} & \textbf{1\,471.5} & \textbf{2\,789.0} \\
        \hline\end{tabular}
    \caption{Parameters of Square-Noise for security level 3 and 5}
        \label{level 3 and 5}
\end{table}

\begin{table}[h]\centering
        \begin{tabular}{|l|c|c|c|}
        \hline
        Scheme                       & Public key & Ciphertext & \textbf{Total} \\
        \hline
        FrodoKEM-640 \cite{Frodo}    & 9.6        & 9.8        & \textbf{19.4}  \\
        \hline
        MinRank-PKE-I \cite{ROMARIC} & 14.7       & 14.2       & \textbf{28.9}  \\
        \hline
        Square-Noise  (ours)         & 214.9      & 363.1      & \textbf{578.0} \\
        \hline
    \end{tabular}
\caption{Sizes of unstructured post-quantum schemes at NIST security level~1 (in kB).}
    \label{comparison}

\end{table}

Finally, in table~\ref{Costs}, we give the measured costs of key generation, encryption and decryption procedures of the instantiation of level-1 Square-Noise, the measurements were made on a proof of concept implementation run on an Intel Xeon at $2.1 GHz$.

\begin{table}[h]\centering \small
        \begin{tabular}{|l|c|c|}
        \hline
        Operation      & Time (in ms) & Cycles (in Mcycles) \\
        \hline
        Key generation & $105$        & $221$               \\
        \hline
        Encryption     & $3.0$        & $6.4$               \\
        \hline
        Decryption     & $0.10$       & $0.21$              \\
        \hline
    \end{tabular}
    \caption{Costs of Square-Noise level-1}
        \label{Costs}
\end{table}

\para{Compression via the systematic form.} As usual in code-based cryptography, $\bm A$ is generated from a seed directly in systematic form $\bm A = (\bm I_k \mid \bm A')$, which yields equivalent decoding instances. Noisy codewords can then be sent with $n-k$ bits instead of $n$: writing $\bm Y_1, \bm E_1$ for the first $k$ columns of $\bm Y, \bm E$, Alice publishes the last $n-k$ columns of
$$
    \bm Y' = \bm Y + \bm Y_1 \bm A = \big(\bm 0 \mid \bm E_2 + \bm E_1 \bm A'\big),
$$
a public function of $(\bm A, \bm Y)$, so security is unchanged. Decryption works the same way with secret key $\bm E_1$, since $\bm V + \bm E_1 \bm U = \bm C + \bm E \bm F^{\top}$, the error, and hence the DFR, is unchanged. The ciphertext $\bm U = \bm A\bm F^{\top}$ already consists of syndromes of length $k$, so the public key and ciphertext have sizes $N_1(n-k)$ and $kN_2 + N_1N_2$ bits (plus a seed). The same trick applies to all schemes of Section~\ref{Alekhnovich} whose public key or ciphertext consists of noisy codewords.

\para{Security levels. } The security levels have been choosen in a similar way as in Kyber \cite{Kyber}:
\begin{itemize}
    \item Level 1: security estimated at $\geq 143$ bits, DFR $\leq 2^{-128}$
    \item Level 3: security estimated at $\geq 207$ bits, DFR $\leq 2^{-160}$
    \item Level 5: security estimated at $\geq 272$ bits, DFR $\leq 2^{-190}$
\end{itemize}

\section{Security analysis} \label{security analysis}

\subsection{Security reduction of the IND-CPA game}

\begin{theorem} \label{security red}
    For any IND-CPA adversary $\mathcal{A}$ against the Square-Noise scheme, there exist adversaries $\mathcal{B}_1, \mathcal B_2$ such that
    $$
        \text{Adv}_{\text{Square-Noise}}^{\text{IND-CPA}}(\mathcal A) \leq N_1\text{Adv}_{DDP}(\mathcal B_1) + N_2\text{Adv}_{DSDP}(\mathcal B_2)
    $$
\end{theorem}

\para{Overview of the proof.} To prove this security reduction, the goal is to first replace $\bm Y$ by a random matrix and then turn the ciphertext into a pair of random matrices. To do so, the proof uses small intermediate steps that turn the rows of $\bm Y$ into uniformly random vectors one by one, and similar steps for $\bm F$.

\begin{proof}
    \begin{center}
        \begin{gameproof}[arg=(\lambda)]

            \begin{pchstack}[boxed]
                % Game 0: real IND-CPA game
                \gameprocedure[]{
                    \pcln \bm A \aupif \ff^{k\times n} \\
                    \pcln \bm X \aupif \ff^{N_1\times k} \\
                    \pcln\bm E \aupif \mathcal S_{n,\te}^{N_1} \\
                    \pcln \bm Y \leftarrow \bm X\bm A + \bm E \\
                    \pcln (\bm m_0, \bm m_1) \leftarrow \mathcal{A}_1(\bm A,\bm Y) \\
                    \pcln b \aupif \{0,1\} \\
                    \pcln \bm C \leftarrow \mathcal{C}_0.encode(\bm m_b) \\
                    \pcln  \bm F \aupif \mathcal{S}_{n,\tf}^{N_2} \\
                    \pcln (\bm C_1,\bm C_2) \leftarrow (\bm A\bm F^{\top},\ \bm Y\bm F^{\top}) \\
                    \pcln \bm c \leftarrow (\bm C_1,\ \bm C_2 + \bm C) \\
                    \pcln b' \leftarrow \mathcal{A}_2(\bm A,\bm Y,\bm c) \\
                    \pcln \textbf{return}\ (b = b')
                }
                % Game 1: public key replaced by a uniform matrix
                \gameprocedure[]{
                    \pcln \bm A \aupif \ff^{k\times n} \\
                    \pcln \bm X \aupif \ff^{N_1\times k} \\
                    \pcln \bm E \aupif \mathcal S_{n,\te}^{N_1} \\
                    \pcln \gamechange{$\bm Y \aupif \ff^{N_1\times n}$} \\
                    \pcln (\bm m_0, \bm m_1) \leftarrow \mathcal{A}_1(\bm A,\bm Y) \\
                    \pcln b \aupif \{0,1\} \\
                    \pcln \bm C \leftarrow \mathcal{C}_0.encode(\bm m_b) \\
                    \pcln  \bm F \aupif \mathcal{S}_{n,\tf}^{N_2} \\
                    \pcln (\bm C_1,\bm C_2) \leftarrow (\bm A\bm F^{\top},\ \bm Y\bm F^{\top}) \\            \pcln \bm c \leftarrow (\bm C_1,\ \bm C_2 + \bm C) \\
                    \pcln b' \leftarrow \mathcal{A}_2(\bm A,\bm Y,\bm c) \\
                    \pcln \textbf{return}\ (b = b')
                }
                % Game 2: ciphertext replaced by a uniform matrix
                \gameprocedure[]{
                    \pcln \bm A \aupif \ff^{k\times n} \\
                    \pcln \bm X \aupif \ff^{N_1\times k} \\
                    \pcln \bm E \aupif \mathcal S_{n,\te}^{N_1} \\
                    \pcln \gamechange{$\bm Y \aupif \ff^{N_1 \times n}$} \\
                    \pcln (\bm m_0, \bm m_1) \leftarrow \mathcal{A}_1(\bm A,\bm Y) \\
                    \pcln b \aupif \{0,1\} \\
                    \pcln \bm C \leftarrow \mathcal{C}_0.encode(\bm m_b) \\
                    \pcln  \bm F \aupif \mathcal{S}_{n,\tf}^{N_2} \\
                    \pcln \gamechange{$(\bm C_1,\bm C_2) \aupif \ff^{k \times N_2} \times \ff^{N_1 \times N_2}$} \\
                    \pcln \bm c \leftarrow (\bm C_1,\ \bm C_2 + \bm C) \\
                    \pcln b' \leftarrow \mathcal{A}_2(\bm A,\bm Y,\bm c) \\
                    \pcln \textbf{return}\ (b = b')
                }
            \end{pchstack}

        \end{gameproof}
    \end{center}

    The first game is exactly the IND-CPA game for the Square-Noise scheme while the third game is a one-time pad.

    To go from game $1$ to game $3$, we define the following intermediate steps:
    \begin{itemize}
        \item $G_{1,i}$ is the game where each row $\bm y_j$ of $\bm Y$ is drawn as
              \begin{itemize}
                  \item a uniformly random vector if $j < i$
                  \item $\bm x_j \bm A + \bm e_j$ with $\bm e_j$ of weight $\te$ otherwise
              \end{itemize}
        \item $G_{2,i}$ is the game where $\bm Y$ is drawn as a uniformly random matrix and each row $\bm f_j$ of $\bm F$ is drawn as
              \begin{itemize}
                  \item a uniformly random vector if $j < i$
                  \item a random vector of weight $\tf$ otherwise
              \end{itemize}
    \end{itemize}
    One can note that $Game_1 = G_{1,0}$, $Game_2 = G_{1,N_1} = G_{2,0}$ and $Game_3 = G_{2,N_2}$.

    \sautligne{1}

    Suppose that there exists an algorithm $\mathcal{D}$ that can distinguish between games $G_{1,i}$ and $G_{1,i+1}$ with advantage $\delta$. Then one can solve the decisional version of the decoding problem $DDP(n,k,\te)$ with the same advantage. \\
    Indeed, given an instance $(\bm B, \bm z)$ of $DDP(n,k,\te)$, one can construct a matrix $\bm Y$ whose rows $\bm y_j$ are defined as follows:
    \begin{itemize}
        \item $\bm y_j$ is a random vector if $j < i$
        \item $\bm y_j = \bm z$ if $j = i$
        \item $\bm y_j = \bm x_j \bm B + \bm e_j$ with $\bm e_j$ of weight $\te$ otherwise
    \end{itemize}
    Then, run the encryption scheme using $(\bm B, \bm Y)$ as the public key and feed the result to the algorithm $\mathcal D$. If $\mathcal D$ outputs $G_{1,i+1}$ then one can conclude that $\bm z$ is a uniformly random vector; otherwise, one can conclude that $\bm z$ is a noisy codeword of $\bm B$. In the end, this solves the decisional version of the decoding problem with advantage $\delta$.

    \sautligne{1}

    Following the same idea, if an algorithm can distinguish between games $G_{2,i-1}$ and $G_{2,i}$ with advantage $\delta$, one can easily build an adversary that solves the decisional version of the syndrome decoding problem with advantage $\delta$.

    \sautligne{1}

    Repeating these small steps $N_1$ times to go from $Game_1$ to $Game_2$ and $N_2$ times to go from $Game_2$ to $Game_3$ results in the inequality given in the theorem and ends the proof.
\end{proof}

\subsection{Search-to-decision reduction}
The decisional problems of Theorem~1 are as hard as their search versions. We
recall the result of Fischer and Stern~\cite{FischerStern} and state its consequence
for Square-Noise. The schemes of Section~3 are covered as the cases $N_1=1$
and $N_2=1$.

\begin{theorem}[Fischer-Stern \cite{FischerStern}]\label{thm:FS}
A distinguisher for $\mathrm{DSDP}(n,k,t)$ with advantage $\varepsilon$ and
running time $T$ yields an algorithm solving $\mathrm{SDP}(n,k,t)$ with
probability $\Omega(\varepsilon)$ in time
$\mathrm{poly}(n,1/\varepsilon)\cdot T$. By the equivalence recalled in
Section~2.3, the same holds for $\mathrm{DDP}(n,k,t)$ and
$\mathrm{DP}(n,k,t)$.
\end{theorem}

\begin{theorem}\label{thm:s2d}
Let $\mathcal{A}$ be an IND-CPA adversary against Square-Noise with advantage
$\varepsilon$ and running time $T$. Then there exists an algorithm running in
time $\mathrm{poly}(n,1/\varepsilon)\cdot T$ that solves either
$\mathrm{DP}(n,k,t_E)$ with probability $\Omega(\varepsilon/N_1)$, or
$\mathrm{SDP}(n,n-k-N_1,t_F)$ with probability $\Omega(\varepsilon/N_2)$.
\end{theorem}

\begin{proof}
By Theorem~1, $\varepsilon\le N_1\,\mathsf{Adv}^{\mathrm{DDP}}(\mathcal{B}_1)+N_2\,\mathsf{Adv}^{\mathrm{DSDP}}(\mathcal{B}_2)$, where $\mathcal{B}_1$ attacks $\mathrm{DDP}(n,k,t_E)$ and $\mathcal{B}_2$ attacks $\mathrm{DSDP}(n,n-k-N_1,t_F)$, the syndromes of the ciphertext being taken with respect to the $(k+N_1)\times n$ matrix formed by $\mathbf{A}$ and $\mathbf{Y}$. Hence $\mathcal{B}_1$ has advantage at least $\varepsilon/(2N_1)$ or $\mathcal{B}_2$ has advantage at least $\varepsilon/(2N_2)$. Both only simulate the IND-CPA game for $\mathcal{A}$, so they run in time $T$ up to an additive polynomial term. Theorem~\ref{thm:FS} applied to the corresponding distinguisher concludes,
since $N_1,N_2\le n$.
\end{proof}

This reduction is not tight, so the parameters are selected from the cost of
the attacks of Section~5.3.

\subsection{Best known attacks} \label{attacks}

An attacker has two options: either retrieve $\bm X, \bm E$ from $\bm A, \bm Y = \bm X \bm A + \bm E$, or retrieve $\bm F$ from $\bm A \ft$ and $\bm Y \ft$. In the first case, the attacker has access to $N_1$ noisy codewords of weight $\te$ of the code generated by $\bm A$ which has dimension $k$ and length $n$. In the second case, the attacker has access to $N_2$ syndromes of weight $\tf$ with respect to the parity-check matrix $\begin{pmatrix} \bm A \\ \bm Y \end{pmatrix}$, defining a code of length $n$, redundancy $k + N_1$, and dimension $n - k - N_1$.

In both cases, the attacker has access to many instances of noisy codewords/syndromes, this is exactly the Decoding One Out Of Many (DOOM) \cite{doom} setup. In both the key and the ciphertext cases, the attacker has access to many noisy codewords (resp.\ syndromes) of the same code, all with errors of the same weight. Since the error weight is sublinear ($O(\sqrt{n})$ here), the best known attacks are Information Set Decoding (ISD) attacks. Introduced in 1962 by Prange \cite{Prange}, ISD-based attacks now exist in many variants such as Stern \cite{Stern}, BJMM \cite{BJMM} and many others. Other types of attacks, such as statistical decoding \cite{statistical}, are less efficient for this range of parameters.

\sautligne{1}

Given $\bm A \aupif \ff^{k \times n}$ and $\ell$ noisy codewords $\bm y_1, \dots, \bm y_\ell$ of the code generated by $\bm A$ with errors of weight $t$, an attacker can exploit the multiple samples in two ways.
\begin{enumerate}
    \item \textbf{Decoding One Out of Many.} The attacker considers the $\ell$ instances of $DP(n,k,t)$ and runs the DOOM attack \cite{doom}, which recovers the error of one of them. Compared with solving a single instance of $DP(n,k,t)$, this saves a factor $\sqrt{\ell}$.
    \item \textbf{Extended code.} The attacker appends $\ell' \leq \ell$ of the noisy codewords to $\bm A$. The resulting code has length $n$ and dimension $k + \ell'$, and contains the $\ell'$ errors as codewords of weight $t$. Finding one of these $\ell'$ codewords saves a factor $\ell'$ compared with finding a codeword of weight $t$ when there is only one. For our range of parameters, finding a single codeword of weight $t$ in such a code is as hard as solving an instance of $DP(n, k + \ell', t)$. This strategy thus trades a gain linear in $\ell'$ against a larger dimension, and the attacker chooses the best $\ell'$.
\end{enumerate}
The same two strategies apply to syndromes, since $\ell$ syndromes of a code are equivalent to $\ell$ noisy codewords of the same code. For the ciphertext, the syndromes are taken with respect to the parity-check matrix $\begin{pmatrix} \bm A \\ \bm Y \end{pmatrix}$ (defining a code of redundancy $k + N_1$); appending $\ell'$ syndromes decreases this redundancy by $\ell'$.

\sautligne{1}

Hence, for a given security parameter $\lambda$, the parameters of the Square-Noise scheme must resist both strategies, i.e.\ satisfy
$$
    \frac{\mathcal{WF}_{ISD}(n,n-k,\te)}{\sqrt{N_1}} \geq 2^{\lambda}
    \quad \text{and} \quad
    \min_{1 \leq \ell' \leq N_1} \frac{\mathcal{WF}_{ISD}(n,n-k-\ell',\te)}{\ell'} \geq 2^{\lambda}
$$
for the key, and
$$
    \frac{\mathcal{WF}_{ISD}(n,k+N_1,\tf)}{\sqrt{N_2}} \geq 2^{\lambda}
    \quad \text{and} \quad
    \min_{1 \leq \ell' \leq N_2} \frac{\mathcal{WF}_{ISD}(n,k+N_1-\ell',\tf)}{\ell'} \geq 2^{\lambda}
$$
for the ciphertext. Here, $\mathcal{WF}_{ISD}(n,r,t)$ denotes the work factor of the best ISD variant on an instance $(\bm H, \bm y)$ with $\bm H \aupif \ff^{r \times n}$ and an error of weight $t$. In practice, a recent work \cite{Valerian} improved attacks in the sublinear refime by a few bits, we took this into account.

The estimates of the work factor of the best ISD-based attack have been extensively tested using the cryptographic estimators \cite{TII}.

\section{Decoding failure rate analysis} \label{DFR}
In this section, we explain how the Decoding Failure Rate (DFR) of the Square-Noise scheme can be computed. In this scheme, the only part that can fail during the decryption process is the run of $\mathcal{C}_0.decode()$ on $\bm C + \bm E \bm F^{\top}$ where $\bm E \bm F^{\top}$ plays the role of the error vector. Hence the DFR depends on two parameters, the total weight of $\bm E \bm F^{\top}$ and the choice of $\mathcal C_0$ made to instantiate the scheme. \\
As in HQC \cite{HQC}, we would ideally like to model the noise as a random vector whose weight follows a binomial distribution for some parameters in order to derive a bound following the template given in HQC for concatenated Reed-Muller/Reed-Solomon codes. In practice, such a model of the weight of $\bm E \bm F^{\top}$ is straightforward in the \emph{Alekhnovich 1} and \emph{Alekhnovich 2} cases, since the coefficients are i.i.d.\ and follow a Bernoulli distribution. However, in the general Square-Noise case, dependencies between coefficients of the noise appear, which makes the DFR much harder to bound. \\
Hence, this section first deals with the extreme \emph{Alekhnovich 1} and \emph{Alekhnovich 2} cases by explaining how the noise can be modelled by a vector of i.i.d.\ Bernoulli random variables and why the independence property is lost when it comes to the Square-Noise case. Next, in order to resolve this issue, we introduce the aligned configuration of concatenated Reed-Muller/Reed-Solomon codes, a specific way to arrange codewords of such codes on $N_1 \times N_2$ grids that allows us to derive an exact DFR bound.

\subsection{Independence of noise coefficients}

In the Square-Noise scheme, the publicly known code $\mathcal{C}_0$ is asked to decode a noisy codeword where the error is a matrix of the form

$$
    \bm L = \bm E \bm F^{\top}
$$
with $\bm E$ (resp.\ $\bm F$) a matrix whose rows are independent vectors of weight $\te$ (resp.\ $\tf$).  Hence, each coefficient $\ell_{i,j}$ of $\bm L$ is the result of the scalar product between two vectors of weight $\te$ and $\tf$
$$
    \ell_{i,j} = \scal{\bm  e_i}{\bm f_j}
$$
which is more likely to be $0$ than $1$ for well chosen $\te, \tf$, resulting in $\bm L$ being of relatively low weight.

More precisely, the scalar product of two vectors of length $n$ and weights $t$ and $t'$ follows a Bernoulli distribution of parameter $\frac{1}{2}(1 - \kappa_{t,n}(t'))$, where $\kappa_{.,.}(\cdot)$ is the Krawtchouk polynomial. The bias is then given by $\tau = \kappa_{t,n}(t')$.

\begin{definition}[Krawtchouk polynomial]
    Given $t \in \nn$, the $(t,n)$-th Krawtchouk polynomial $\kappa_t$ is given by
    $$
        \kappa_{t,n}(x) = \frac{1}{\binomial{n}{t}}\somme{j = 0}{t} (-1)^j \binomial{x}{j} \binomial{n - x}{t - j}
    $$
\end{definition}

\subsubsection{The extreme cases. }

Predicting the weight of $\bm L$ in the extreme cases where $\bm E$ or $\bm F$ consists of a single row (i.e.\ $N_1 = 1$ or $N_2 = 1$) is rather simple.

Suppose in this paragraph that $\bm E$ consists of a single row $\bm E = \bm e$ of weight $\te$ ($N_1 = 1$); the case $N_2 = 1$ is identical. Since, in this case, $\bm L = \bm e \bm F^{\top}$ is a single row vector, we also write $\bm L = \bm \ell = (\ell_i)_{1 \leq i \leq N_2}$. \\
For every $\ell_i$ we have
$$
    \ell_i = \scal{\bm e}{\bm f_i}
$$
and since every $\bm f_i$ is independently drawn from the others, the coordinates $\ell_i$ are independent. This yields the following proposition.

\begin{proposition}
    Given a random vector $\bm e \in \ff^{n}$ of weight $\te$ and a random matrix $\bm F \in \ff^{N_2 \times n}$ whose rows are independent random vectors of weight $\tf$, the weight of $\bm \ell = \bm e \bm F^{\top}$ follows a binomial distribution of parameters $\gp{N_2, \frac{1}{2}\gp{1 - \kappa_{\te,n}(\tf)}}$.
\end{proposition}

\sautligne{1}

Starting from this noise model, one can easily derive a bound on the DFR depending on the code $\mathcal C_0$ used to instantiate the scheme. In the case where $\C_0$ is a concatenated Reed-Muller/Reed-Solomon code, one can follow the template given in HQC \cite{HQC}.

\subsubsection{The Square-Noise case. }

In the Square-Noise case ($N_1 \neq 1$ and $N_2 \neq 1$), however, the coefficients of $\bm L$ are not independent. Indeed, fix $\bm E$ and let $\bm e_i, \bm e_{i'}$ be two rows of $\bm E$ with $\mathrm{supp}(\bm e_i) \cap \mathrm{supp}(\bm e_{i'}) \neq \emptyset$. The rows $\bm e_i \ft$ and $\bm e_{i'} \ft$ of $\bm L$ are then sums of columns of $\bm F$ that share common terms, namely the columns indexed by $\mathrm{supp}(\bm e_i) \cap \mathrm{supp}(\bm e_{i'})$, so they cannot be independent. \\
A complete proof of non independence in the Square-Noise case is given in Appendix~\ref{non independence}

However, the difference between the actual weight distribution and the binomial model is rather small. This is shown by the following proposition, the proof can be found in the Appendix.

\begin{proposition} \label{moment}
    With the same notation, for all $i,j$, let $X_{i,j} \in \{0,1\}$ be the random variable equal to the value of $\ell_{i,j} \in \GF{2}$. Let $W = \somme{i,j}{} X_{i,j}$ be the weight of $\bm L$ and $B \sim Bin(N_1N_2,p)$. Then the moment generating functions of $W$ and $B$ only differ in terms of order $4$ and higher.
\end{proposition}

Bounding the DFR in the Square-Noise case is much more challenging, since dependencies appear in specific sets of coefficients. Even though Proposition~\ref{moment} shows that the dependencies only create a relatively small deviation from true independence across the coefficients, this deviation cannot be ignored.

To solve the issue raised in this part for the Square-Noise case, we now present an exact DFR bound that can be obtained when the inner codewords are exactly aligned with the rows of $\bm L$.

\subsection{A DFR bound with aligned inner codewords}

In this subsection, we suppose that $\bm C$ is a codeword of a concatenated Reed-Muller/Reed-Solomon code arranged on a 2D grid of size $N_1 \times N_2$. The goal is to derive a bound on the decoding failure rate of $\bm C + \bm E \ft$, where $\bm E \in \ff^{N_1 \times n}$ and $\bm F \in \ff^{N_2 \times n}$ are random matrices whose rows are independent uniformly random vectors of $\ff^{n}$ of weight $\te$ and $\tf$ respectively. \\
We add the alignment property: the external code has length $N_1$, the internal code has length $N_2$, and each internal codeword of $\bm C$ lies entirely in a single row of $\bm C$. Under this alignment property, the error affecting a given inner codeword has exactly i.i.d.\ Bernoulli coefficients. This is due to the fact that the coefficients of a row $\bm e_i \ft$ are independent of each other. Hence, the alignment property greatly simplifies the DFR analysis, since the dependencies now only appear at the external decoding level.

\para{Remark. } Note that this alignment property is specific to codes with a concatenated structure.

\sautligne{1}

\para{Notations. } For the rest of this subsection, we fix the following notations:
\begin{itemize}
    \item $\mathrm{Fail}$ is the event ``the decoding of $\bm C + \bm E \ft$ fails'';
    \item $\mathrm{fail}_i$ is the event ``the decoding of the $i$-th inner codeword fails'';
    \item $\bm e_1, \dots ,\bm e_{N_1}$ are the rows of $\bm E$;
    \item $\bm f_1, \dots , \bm f_{N_2}$ are the rows of $\bm F$;
    \item $\bm{cf}_1, \dots , \bm{cf}_n \in \ff^{N_2}$ are the columns of $\bm F$;
    \item the internal code is an $[N_2,k_i,d_i]$ repeated Reed-Muller code;
    \item the external code is an $[N_1,k_e,d_e]$ Reed-Solomon code.
\end{itemize}

\sautligne{1}

\para{The two dependencies. } The difficulty of deriving a bound on the DFR without any hypothesis comes from two phenomena that prevent modelling the coefficients of the error matrix $\bm E \ft$ as i.i.d.\ Bernoulli variables. The two obstacles are:
\begin{enumerate}
    \item the fixed weight of the rows of $\bm F$ $\rightarrow$ the coordinates of a given row of $\bm F$ are not i.i.d.;
    \item the coordinates shared by $\bm e_1, \dots ,\bm e_{N_1}$ $\rightarrow$ if two rows $\bm e_i, \bm e_k$ both have a $1$ at the same position $r$, then $\bm e_i \ft$ and $\bm e_k \ft$ are both sums of columns that include $\bm{cf}_r$, thus, they are not independent.
\end{enumerate}
In particular, given $\bm e_i$, the larger its intersection set $I_i = \{j \not = i, \; supp(\bm e_i) \cap supp(e_j) \not = \emptyset\}$, the more the $i$-th row $\bm e_i \ft$ of $\bm E \ft$ is correlated with $\{\bm e_j \ft, j \in I_i\}$.

\sautligne{1}

\begin{comment}

\para{Overview of the bound. } To derive a bound on the DFR, the idea is to deal with the two dependencies separately. The first one is handled by replacing the distribution of $\bm F$ by $N_2 \times n$ i.i.d.\ Bernoulli variables with an appropriate parameter, at the cost of a small factor in the bound. The second one is handled by attributing to each coordinate (i.e.\ column of $\bm F$) a score representing how much this coordinate makes the result deviate from what we would get if everything were independent. We distinguish three behaviors:
\begin{enumerate}
    \item the coordinate lies in the support of a single row $\bm e_i$: the score is neutral;
    \item the coordinate lies in the supports of several rows $\bm e_i$, none of which is over-shared: this is likely to happen, but the score is manageable;
    \item the coordinate lies in the support of several rows on of which is  ``over-shared'', i.e.\ a row with too many shared coordinates: this is unlikely to happen, and the score is compensated by this low probability.
\end{enumerate}
The total score of a configuration with $\bm e_1, \dots ,\bm e_{N_1}$ fixed is then determined by the number of coordinates in each case. When averaging over the choice of $\bm e_1, \dots ,\bm e_{N_1}$, it only remains to derive the distribution of the behavior of each coordinate $j \in \interent{1,n}$.

\end{comment}

\para{Overview of the proof of the bound. } In order to derive a bound on the DFR, the challenge is to deal with the two aforementioned types of dependencies; the alignment property is what makes everything work. Thanks to this property, each inner codeword $\bm c_i$ is affected by the noise $\bm e_i \ft$, which is exactly a vector of i.i.d.\ Bernoulli random variables; hence, the decoding failure rate of a single inner codeword is easily obtained without dealing with either of the two dependencies. However, as mentioned above, the inner codeword failure events are not independent of each other, because two inner noises $\bm e_i \ft$ and $\bm e_{i'} \ft$  may involve common coefficients of $\bm F$. \\
To circumvent this issue, the idea is to use the fact that, on average, a row $\bm e_i$ will have a rather small intersection set $I_i$; hence, the decoding event of the $i$-th codeword should be close to independent. To exploit this idea, the goal of the proof is, for every possible $\bm E$, to estimate how far the inner decoding failure events are from being independent, by attributing a score to each row of $\bm E$. The lower the score, the closer to independence. Given a row $\bm e_i$, two behaviors have to be distinguished:
\begin{itemize}
    \item the intersection set is relatively small: this is very likely to happen, but the score is rather small;
    \item the row is ``over-shared'', i.e.\ the intersection set is too large: the score is high, but this is very unlikely to happen.
\end{itemize}
In both cases, the impact of a row is given by its score multiplied by its likelihood. Then, for any fixed $\bm E$, defining the score of $\bm E$ as the product of the impacts of all its rows, the failure rate over the choice of $\bm F$ can easily be bounded by the failure rate under the full independence assumption for $\{ \mathrm{fail}_i \}$, multiplied by the score of $\bm E$.

Once the score assignment is done, it suffices to average the decoding failure rate over the choice of $\bm E$ to conclude.

Following this template, the proof proceeds in $5$ distinct steps.

\begin{itemize}
    \item \textbf{Step 1.} Rephrase the failure probability ($\mathrm{Fail}$) in terms of failures of the inner decoder ($\mathrm{fail}_i$). It makes it possible to use the alignment property.
    \item \textbf{Step 2.} Replace $\bm F$ by a matrix with i.i.d.\ Bernoulli coefficients. It resolves the first type of dependency.
    \item \textbf{Step 3.} Fix $\bm E$ and bound the score of non-over-shared rows. First step of the score assignment process.
    \item \textbf{Step 4.} Fix $\bm E$ and bound the score of the over-shared rows. Finish the score assignment process.
    \item \textbf{Step 5.} Average over the choice of $\bm E$. Conclude the proof.
\end{itemize}

The following results will be useful, their proofs can be found in the Appendix.

\begin{restatable}{lemma}{Tparmin} \label{T parmi n}
    Let $T - 1$ be the decoding capacity of the external Reed-Solomon code and $N_1$ its length. Then
    $$
        \prob(\mathrm{Fail}) \leq \binomial{N_1}{T} \prob \gp{\bigcap_{i = 1}^T \mathrm{fail}_i}.
    $$
\end{restatable}

\begin{restatable}{lemma}{concurrents} \label{Concurrents}
    Let $\mathcal S$ be the set of supports of the codewords of weight $\frac{N_2}{2}$ of the internal (repeated) Reed-Muller code. If the internal decoder fails to decode $\bm c + \bm x$, then
    \begin{itemize}
        \item there exists $S \in \mathcal S$ such that
              $$
                  |\mathrm{supp}(\bm x) \cap S| \geq \frac{|S|}{2} = \frac{N_2}{4}.
              $$
        \item $\mathrm{fail}_i \subset \bigcup_{S \in \mathcal S} |\mathrm{supp}(\bm x) \cap S| \geq \frac{N_2}{4}$
    \end{itemize}

\end{restatable}

\para{Remark. } Note that this lemma holds only when the inner code used in $\C$ is a (repeated) Reed-Muller code.

\begin{restatable}{lemma}{Bernoulli} \label{Bernoulli}
    Let
    $$
        b = \underset{0 \leq a \leq \min(T\te, \tf)}{\max} \frac{\binomial{n - T\te}{\tf - a} \Big/ \binomial{n}{\tf}}{\gp{\frac{\tf}{n}}^a \gp{1 - \frac{\tf}{n}}^{T \te - a}}.
    $$
    Then
    $$
        \prob\gp{\bigcap_{i = 1}^{T} \mathrm{fail}_i \,\Big|\, \bm e_1, \dots , \bm e_T} \leq b^{N_2} \, \prob\gp{\bigcap_{i = 1}^{T} \mathrm{fail}'_i \,\Big|\, \bm e_1, \dots , \bm e_T},
    $$
    where $\mathrm{fail}'_i$ is the event ``the decoding of the $i$-th inner codeword fails'' when $\bm F$ is drawn as $Ber(\frac{\tf}{n})^{\otimes N_2 \times n}$.
\end{restatable}

We adapt the notation to the case where $\bm F$ is drawn as $Ber(\frac{\tf}{n})^{\otimes N_2 \times n}$.
\para{Notations. } Given $S \in \mathcal S$, we respectively denote by $fail'_i$ and $\mathrm{fail}'_{i,S}$ the events ``the decoding of the $i$-th inner codeword fails'' and ``$|\mathrm{supp}(\bm e_i \ft) \cap S| \geq \frac{N_2}{4}$'' when $\bm F$ is drawn as $Ber(\frac{\tf}{n})^{\otimes N_2 \times n}$.

\begin{definition}[Negative association]
    Real random variables $X_1,\dots,X_N$ are \emph{negatively associated} if, for every pair of \textbf{disjoint} subsets $A,B\subseteq\{1,\dots,N\}$ and every pair of functions $f$ of $X_A=(X_a)_{a\in A}$ and $h$ of $X_B=(X_b)_{b\in B}$ that are \textbf{non-decreasing} in each of their arguments,
    \[
        \E\big[f(X_A)\,h(X_B)\big]\;\le\;\E\big[f(X_A)\big]\,\E\big[h(X_B)\big].
    \]
\end{definition}

\begin{lemma}[\cite{negative_association}]\label{lemma negative association}
    The following three results hold.
    \begin{itemize}
        \item \textbf{Permutation distributions.} If $(X_1,\dots,X_N)$ is a uniformly random permutation of a fixed vector $(x_1,\dots,x_N)\in\mathbb R^N$, then $X_1,\dots,X_N$ are negatively associated.
        \item \textbf{Union of independent families.} The union of independent negatively associated families is negatively associated.
        \item \textbf{Products of non-negative non-decreasing functions.} Let $X_1,\dots,X_N$ be negatively associated, let $A_1,\dots,A_m\subseteq\{1,\dots,N\}$ be pairwise disjoint, and for each $j$ let $f_j$ be a \textbf{non-negative} function of $X_{A_j}$, non-decreasing in each argument. Then
              $
                  \E\Big[\prod_{j=1}^{m}f_j(X_{A_j})\Big]\;\le\;\prod_{j=1}^{m}\E\big[f_j(X_{A_j})\big].
              $
    \end{itemize}
\end{lemma}

\begin{restatable}{corollary}{negative} \label{corollaty negative association}
    For every $1 \leq i \leq N_1$ and $1 \leq j \leq n$, denote by $X_{i,j}$ the coefficient of $\bm E$ at position $(i,j)$. The family $(X_{i,j})_{\substack{1 \leq i \leq N_1 \\ 1 \leq j \leq n}}$ is negatively associated.
\end{restatable}

\begin{proof}
    The $i$-th row of $\bm E$ is $(X_{i,j})_{1 \leq j \leq n}$. It is a uniformly random vector of weight $\te$, i.e.\ a uniformly random permutation of the vector $(1, \dots ,1, 0 , \dots ,0)$ of weight $\te$. By the first point of Lemma~\ref{lemma negative association}, for all $1 \leq i \leq N_1$, the family $(X_{i,j})_{1 \leq j \leq n}$ is negatively associated. Since the rows of $\bm E$ are mutually independent, the second point of the lemma concludes the proof.
\end{proof}

\begin{restatable}{lemma}{flip}[Flip lemma] \label{lemma flip}
    Assume $0 < \frac{\tf}{n} \leq \frac{1}{2}$ and let $0 \leq \delta < \te$. Let $p_\delta = \frac{1}{2}\gp{1 - \gp{1 - 2 \frac{\tf}{n}}^{\te - \delta}}$ and, for $0 \leq \alpha \leq \frac{N_2}{2}$,
    $$
        \phi_{\delta}(\alpha) = \prob \gp{B_1 + B_2 \geq \frac{N_2}{4}}, \qquad B_1 \sim Bin\gp{\tfrac{N_2}{2} - \alpha,\, p_{\delta}}, \quad B_2 \sim Bin(\alpha,\, 1 - p_{\delta}),
    $$
    where $B_1$ and $B_2$ are independent. In other words, $\phi_\delta(\alpha)$ is the probability that a set $S$ of $\frac{N_2}{2}$ positions receives at least $\frac{N_2}{4}$ errors, when each position is erroneous independently with probability $p_\delta$, except $\alpha$ \emph{flipped} positions which are erroneous with probability $1 - p_\delta$. Write $\phi_\delta = \phi_\delta(0)$ and $r_\delta = \frac{\phi_\delta(1)}{\phi_\delta(0)}$. Then the ratio $\frac{\phi_\delta(\alpha+1)}{\phi_\delta(\alpha)}$ is non-increasing in $\alpha$ and $r_\delta \geq 1$. Moreover, for every integer $0 \leq \eta < \frac{N_2}{2}$, setting
    $$
        r_{\delta,\eta} = \frac{\phi_\delta(\eta + 1)}{\phi_\delta(\eta)}, \qquad \Phi_{\delta,\eta} = \phi_\delta(\eta)\, r_{\delta,\eta}^{-\eta},
    $$
    we have $r_{\delta,\eta} \geq 1$, $\Phi_{\delta,\eta} \leq 1$ and, for every $0 \leq \alpha \leq \frac{N_2}{2}$,
    $$
        \phi_\delta(\alpha) \leq \Phi_{\delta,\eta} \min\gp{r_{\delta,\eta}^{\alpha}, \frac{1}{\Phi_{\delta,\eta}}}.
    $$
    For $\eta = 0$, we have $r_{\delta,0} = r_\delta$ and $\Phi_{\delta,0} = \phi_\delta$, and this reads $\phi_\delta(\alpha) \leq \phi_\delta \min\gp{r_\delta^{\alpha}, \frac{1}{\phi_\delta}}$.
\end{restatable}

\begin{theorem} \label{theorem DFR}
    Assume $T\te \leq n$ and $0 < \frac{\tf}{n} \leq \frac{1}{2}$. Let $\theta : \{0, \dots, \te - 1\} \rightarrow \{0, \dots, \frac{N_2}{2} - 1\}$ be a map such that $\theta(0) = 0$, and write $r^*_\delta = r_{\delta,\theta(\delta)}$ and $\Phi^*_\delta = \Phi_{\delta,\theta(\delta)}$ (Lemma~\ref{lemma flip}). For every integer $1 \leq \bar{\delta} < \te$ and every real $\xi \geq 1$,
    $$
        \prob(\mathrm{Fail}) \leq \binomial{N_1}{T} b^{N_2} \somme{k = 0}{T} \binomial{T}{k} \xi^{-(T - k)\bar{\delta}} u^{k} \gamma_{k}^n,
    $$
    where $b$ is defined in Lemma~\ref{Bernoulli}, and $u$ and $\gamma_k$ are defined in the proof below. For $\theta \equiv 0$, we have $r^*_\delta = r_\delta$ and $\Phi^*_\delta = \phi_\delta$.
\end{theorem}

\begin{proof}

    Recall the five steps followed by the proof.
    \begin{itemize}
        \item \textbf{Step 1.} Rephrase the failure probability in terms of failures of the inner decoder (Lemma~\ref{T parmi n})
        \item \textbf{Step 2.} Replace $\bm F$ by a matrix with i.i.d.\ Bernoulli coefficients (Lemma~\ref{Bernoulli})
        \item \textbf{Step 3.} Fix $\bm E$ and bound the score of non-over-shared rows (Lemma~\ref{lemma flip})
        \item \textbf{Step 4.} Fix $\bm E$ and bound the score of the over-shared rows
        \item \textbf{Step 5.} Average over the choice of $\bm E$ (Lemma~\ref{lemma negative association})
    \end{itemize}

    \para{Step 1.} \\
    Using Lemma~\ref{T parmi n}, the DFR can be bounded as follows:
    \begin{align}
        \prob(\mathrm{Fail}) & \leq \binomial{N_1}{T} \prob \gp{\bigcap_{i = 1}^T \mathrm{fail}_i}                                                            \\
                             & = \binomial{N_1}{T} \mathbb E \left[ \prob \gp{\bigcap_{i = 1}^T \mathrm{fail}_i \,\Big|\, \bm e_1, \dots , \bm e_T}  \right].
    \end{align}
    The goal is now to first bound $\prob \gp{\bigcap_{i = 1}^T \mathrm{fail}_i \,\Big|\, \bm e_1, \dots , \bm e_T}$, and then to average over the choice of $\bm e_1, \dots , \bm e_T$.\\

    \para{Step 2.} \\
    Using Lemma~\ref{Bernoulli}, we get
    $$
        \prob \gp{\bigcap_{i = 1}^T \mathrm{fail}_i \,\Big|\, \bm e_1, \dots , \bm e_T} \leq b^{N_2} \, \prob \gp{\bigcap_{i = 1}^T \mathrm{fail}'_i \,\Big|\, \bm e_1, \dots , \bm e_T}.
    $$
    Since we only work with events where $\bm F$ is drawn as $Ber(\tf/n)^{\otimes (N_2 \times n)}$, we assume for the rest of the proof that $\bm F$ is drawn in this way. In particular, the columns $\bm{cf}_1, \dots, \bm{cf}_n$ are independent, with i.i.d.\ $Ber(\tf/n)$ coefficients. \\
    Then, using Lemma~\ref{Concurrents} and a union bound over $\mathcal{S}^T$
    \begin{align}
        \prob \gp{\bigcap_{i = 1}^T \mathrm{fail}_i \,\Big|\, \bm e_1, \dots , \bm e_T} & \leq b^{N_2} \, \prob \gp{\bigcap_{i = 1}^T \mathrm{fail}'_i \,\Big|\, \bm e_1, \dots , \bm e_T}                                               \\
                                                                                        & \leq  b^{N_2} \, \somme{\sigma \in \mathcal{S}^T}{}\prob \gp{\bigcap_{i = 1}^T \mathrm{fail}'_{i,\sigma_i} \,\Big|\, \bm e_1, \dots , \bm e_T}
    \end{align}

    This is where the dependencies come into play. For example, if the rows $\bm e_1, \bm e_2$ share many coordinates in their supports, then, for $S \in \mathcal S$, the events $\mathrm{fail}'_{1,S}$ and $\mathrm{fail}'_{2,S}$ are naturally highly correlated. Since the dependencies come from the coordinates $j \in \interent{1,n}$ that are shared by more than one row of $\bm E$, we introduce the following notations to distinguish the shared coordinates from the others.

    \sautligne{1}

    \para{Notations. } Given a coordinate $j \in \interent{1,n}$, let $M(j) = \{ i \in \interent{1,T}, \; j \in \mathrm{supp}(\bm e_i) \}$ be the set of rows that contain $j$, and $m(j) = |M(j)|$ its multiplicity. We also use the following notation:
    \begin{itemize}
        \item $\Delta = \{j, \; m(j) \geq 2\}$ the coordinates shared by several rows among $\bm e_1, \dots ,\bm e_T$;
        \item $\Delta_i = \Delta \cap \mathrm{supp}(\bm e_i)$ the coordinates that $\bm e_i$ shares with other rows;
        \item $\delta_i = |\Delta_i|$ the number of shared coordinates of $\bm e_i$.
    \end{itemize}

    \para{Step 3.}
    To deal with the dependencies, fix $\bm e_1, \dots , \bm e_T$ and split $\bm e_i \ft$ into two parts, an uncorrelated one and a correlated one:
    \begin{align}
        \bm e_i \ft & = \somme{j \in \mathrm{supp}(\bm e_i)}{} \bm{cf}_j                                                          \\
                    & = \somme{j \in \mathrm{supp}(\bm e_i) \setminus \Delta_i }{} \bm{cf}_j + \somme{j \in \Delta_i}{} \bm{cf}_j \\
                    & = \bm x_i + \bm y_i,
    \end{align}
    with $\bm x_i$ the uncorrelated part and $\bm y_i$ the correlated one. The part $\bm x_i$ is called uncorrelated because it only involves Bernoulli variables (coefficients of $\bm F$) that appear in no other $\bm x_{i'}$ and in no $\bm y_{i'}$. Hence, $\bm x_1, \dots, \bm x_T$ and $(\bm{cf}_j)_{j \in \Delta}$ are mutually independent.\\
    Each coefficient of $\bm x_i$ is a sum of exactly $\te - \delta_i$ independent Bernoulli variables of parameter $\frac{\tf}{n}$. By the piling-up lemma, it follows a Bernoulli distribution of parameter $p_{\delta_i} = \frac{1}{2}\gp{1 - \gp{1 - 2 \frac{\tf}{n}}^{\te - \delta_i}}$. Note that $p_{\delta_i} > 0$ requires $\delta_i < \te$.
    Given $S \in \mathcal S$, if $\bm y_i$ is fixed, then $|\mathrm{supp}(\bm e_i \ft) \cap S|$ is distributed as a sum of two independent binomial variables:
    $$
        |\mathrm{supp}(\bm e_i \ft) \cap S| \sim Bin(|S| - \alpha,p_{\delta_i}) + Bin( \alpha, 1 - p_{\delta_i}),
    $$
    where $\alpha = |\mathrm{supp}(\bm y_i) \cap S|$. Indeed, on a position of $S$ where $\bm y_i$ is $0$, the bit of $\bm e_i \ft$ is equal to the bit of $\bm x_i$, which is $1$ with probability $p_{\delta_i}$. On a position where $\bm y_i$ is $1$, this bit is flipped, and it is $1$ with probability $1 - p_{\delta_i}$. Hence, the probability that a row $\bm e_i \ft$ admits $S$ as a failure, given $\bm y_i$, is the quantity $\phi_{\delta_i}(\alpha)$ defined in Lemma~\ref{lemma flip}:
    \begin{align}
        \prob \gp{|\mathrm{supp}(\bm e_i \ft) \cap S| \geq \frac{N_2}{4} \,\Big|\, \bm e_1, \dots , \bm e_T, \bm y_i} & = \prob \gp{Bin(|S| - \alpha,p_{\delta_i}) + Bin( \alpha, 1 - p_{\delta_i}) \geq \frac{N_2}{4}}                 \\
                                                                                                                      & = \phi_{\delta_i}(\alpha)                                                                                       \\
                                                                                                                      & \leq \Phi^*_{\delta_i} \min \gp{(r^*_{\delta_i})^{\alpha}, \frac{1}{\Phi^*_{\delta_i}}}, \label{cout par coord}
    \end{align}
    where the last inequality is Lemma~\ref{lemma flip} with $\eta = \theta(\delta_i)$.

    \para{Remark (what Lemma~\ref{lemma flip} means here). } The vector $\bm y_i$ gathers the contributions of the shared columns to the $i$-th row. A position where $\bm y_i$ equals $1$ is \emph{flipped}: it is erroneous with probability $1 - p_{\delta_i} > \frac{1}{2}$ instead of $p_{\delta_i}$. Lemma~\ref{lemma flip} quantifies the effect of these flips on a challenge set $S$:
    \begin{itemize}
        \item the first flipped position of $S$ multiplies the probability that $S$ makes the inner decoder fail by $r_{\delta_i}$;
        \item each additional flip multiplies it by at most the same factor, so that $\alpha$ flips cost at most a factor $r_{\delta_i}^{\alpha}$. The cap $1/\phi_{\delta_i}$ only expresses that a probability is at most $1$.
    \end{itemize}
    The geometric form $r_{\delta_i}^{\alpha}$ is what makes the rest of the proof work. Below, the number of flipped positions of $S$ is bounded by the sum, over the shared columns $\bm{cf}_j$ of the row ($j \in \Delta_i$), of the number of ones of $\bm{cf}_j$ in $S$. The geometric form then turns the effect of $\bm y_i$ into a product of factors, one per shared column. In other words, \eqref{cout par coord} estimates the cost of the shared coordinates, and the geometric form is well suited to a coordinate-by-coordinate decomposition. \\
    In~\eqref{cout par coord}, Lemma~\ref{lemma flip} is used at the tangency point $\theta(\delta_i)$ rather than at $0$. Since the ratios $\phi_{\delta_i}(\alpha+1)/\phi_{\delta_i}(\alpha)$ decrease, the slope $r^*_{\delta_i} \leq r_{\delta_i}$ is smaller, at the price of a larger constant $\Phi^*_{\delta_i} \geq \phi_{\delta_i}$. The constant is paid once per row, whereas the slope is paid for each shared coordinate, raised to the power $m(j)$ in $\chi_{m(j)}$ below. For $\theta \equiv 0$, one recovers the bound $\phi_{\delta_i}(\alpha) \leq \phi_{\delta_i} \min\gp{r_{\delta_i}^{\alpha}, 1/\phi_{\delta_i}}$ described above.

    \sautligne{1}

    Let $H \subset \interent{1, T}$ be such that $\delta_i < \te$ for all $i \in H$, and let $\sigma \in \mathcal S^T$. If the rows $\bm e_1, \dots ,\bm e_T$ and the columns $\{ \bm{cf}_j, j \in \Delta \}$ are fixed, then all $\bm y_i$ are fixed and, for $i \in H$, the event $\mathrm{fail}'_{i,\sigma_i}$ only depends on $\bm x_i$. Since the $\bm x_i$ are mutually independent and independent of $(\bm{cf}_j)_{j \in \Delta}$, it follows that
    \begin{align}
        \prob\gp{\bigcap_{i \in H} \mathrm{fail}'_{i,\sigma_i} \,\Big|\, (\bm e_i)_{i \leq T}, (\bm{cf}_j)_{j \in \Delta}} & = \prod_{i \in H}^{} \prob\gp{ \mathrm{fail}'_{i,\sigma_i} \,\Big|\, (\bm e_i)_{i \leq T}, (\bm{cf}_j)_{j \in \Delta}} \\
                                                                                                                           & = \prod_{i \in H}^{} \phi_{\delta_i} (|\mathrm{supp}(\bm y_i) \cap \sigma_i|).
    \end{align}
    Recalling that $\bm y_i = \somme{j \in \Delta_i }{} \bm{cf}_j$, we have $\mathrm{supp}(\bm y_i) \cap \sigma_i \subset \bigcup_{j \in \Delta_i} \gp{\mathrm{supp}(\bm{cf}_j) \cap \sigma_i}$, hence
    \begin{align}
        |\mathrm{supp}(\bm y_i) \cap \sigma_i| & \leq \somme{j \in \Delta_i}{} |\mathrm{supp}(\bm{cf}_j) \cap \sigma_i| \\
                                               & = \somme{j \in \Delta_i}{} a_{i,j}(\sigma_i),
    \end{align}
    with $a_{i,j}(\sigma_i) = |\mathrm{supp}(\bm{cf}_j) \cap \sigma_i|$. \\
    Using Lemma~\ref{lemma flip} with $\eta = \theta(\delta_i)$, the fact that $\alpha \mapsto \min(r^\alpha, c)$ is non-decreasing, and the inequality $\min(r^{a+a'}, c) \leq \min(r^{a}, c)\min(r^{a'}, c)$ for $r, c \geq 1$, it follows that
    \begin{align}
        \phi_{\delta_i}(|\mathrm{supp}(\bm y_i) \cap \sigma_i|) & \leq \Phi^*_{\delta_i} \min \gp{(r^*_{\delta_i})^{|\mathrm{supp}(\bm y_i) \cap \sigma_i|}, \frac{1}{\Phi^*_{\delta_i}}}   \\
                                                                & \leq \Phi^*_{\delta_i} \min \gp{(r^*_{\delta_i})^{\sum_{j \in \Delta_i} a_{i,j}(\sigma_i)}, \frac{1}{\Phi^*_{\delta_i}}}  \\
                                                                & \leq \Phi^*_{\delta_i}  \prod_{j \in \Delta_i} \min\gp{(r^*_{\delta_i})^{a_{i,j}(\sigma_i)}, \frac{1}{\Phi^*_{\delta_i}}}
    \end{align}
    and then
    \begin{align}
        \prob\gp{\bigcap_{i \in H} \mathrm{fail}'_{i,\sigma_i} \,\Big|\, (\bm e_i)_{i \leq T}, (\bm{cf}_j)_{j \in \Delta}} \leq \prod_{i \in H}^{} \Phi^*_{\delta_i}  \prod_{j \in \Delta_i} \min\gp{(r^*_{\delta_i})^{a_{i,j}(\sigma_i)}, \frac{1}{\Phi^*_{\delta_i}}}. \label{eq:all-fixed}
    \end{align}
    This inequality says that each row $\bm e_i \ft$, $i \in H$, costs the price of its independent part ($\Phi^*_{\delta_i}$, equal to $\phi_{\delta_i}$ when $\theta(\delta_i) = 0$) multiplied by the cost of each of its shared coordinates ($\min((r^*_{\delta_i})^{a_{i,j}(\sigma_i)}, 1/ \Phi^*_{\delta_i})$), the cost of a shared coordinate being measured by the size of its intersection with the challenge set ($a_{i,j}(\sigma_i)$).

    Starting from~\eqref{eq:all-fixed}, the goal is now to average over the choice of $(\bm{cf}_j)_{j \in \Delta}$ and to remove the dependency on $\sigma$, in order to obtain a proper bound on $\prob \gp{\bigcap_{i \in H} \mathrm{fail}'_{i} \,|\, \bm e_1, \dots , \bm e_T}$. This is done by the following proposition, the proof is in the Appendix.

    \begin{proposition} \label{prop1}
        Let $H \subset \interent{1,T}$ be such that $\delta_i < \te$ for all $i \in H$. Then
        \begin{equation}
            \prob \gp{\bigcap_{i \in H} \mathrm{fail}'_i \,\Big|\, \bm e_1, \dots , \bm e_T}  \leq |\mathcal S|^{|H|} \prod_{i \in H}^{} \Phi^*_{\delta_i} \prod_{j \in \Delta_i} \chi_{m(j)}(\delta_i). \label{eq:H-bound}
        \end{equation}
        where
        $$
            \chi_m(\delta) = \gp{\mathbb{E}\left[ \min\gp{(r^*_{\delta})^A, \frac{1}{\Phi^*_{\delta}}}^{m} \right]}^{1/m}, \quad A \sim Bin(N_2/2, \tf/n).
        $$
    \end{proposition}

    However, with $H = \interent{1,T}$, this bound has a major issue: the cost of a shared coordinate is very loosely estimated and grows geometrically, with the consequence that a highly correlated row $\bm e_i$ (i.e.\ such that $\delta_i$ is large) is very poorly estimated. To solve this issue, we choose $H = \{i, \; \delta_i \leq \bar{\delta}\}$ for a threshold $1 \leq \bar{\delta} < \te$, i.e.\ we only analyze the rows that are not too highly correlated, and the cost of the highly correlated rows is paid by the probability that a row is highly correlated. The other benefit of this technique is that the cost of a row in $H$ can be upper bounded by the maximal cost over the rows with $\delta \leq \bar{\delta}$, which removes the dependency on $\delta$. \\

    \sautligne{1}

    \para{Step 4.} \\
    Choosing $H = \{i, \; \delta_i \leq \bar{\delta}\}$ splits the rows into two regimes: the over-shared regime $\delta_i > \bar{\delta}$ and the reasonable one $\delta_i \leq \bar{\delta}$. The next proposition makes it possible to treat both regimes separately, the proof can be found in the Appendix.

    \begin{proposition} \label{prop2}
        Let $1 \leq \bar{\delta} < \te$ be an integer, $\xi \geq 1$ a real number, and $H = \{i, \; \delta_i \leq \bar{\delta}\}$. Then
        $$
            \prob \gp{\bigcap_{i = 1}^T \mathrm{fail}'_i \,\Big|\, \bm e_1, \dots , \bm e_T} \leq \somme{K \subset \interent{1,T}}{} \xi^{-(T - |K|)\bar{\delta}} u^{|K|} \prod_{j = 1}^{n} W(L_K(j),L_{\bar{K}}(j))
        $$
        where $ g(m) = \max\gp{1, \; \underset{1 \leq \delta \leq \bar{\delta}}{\max} \gp{\frac{\Phi^*_{\delta}}{\phi_0}}^{1/\delta} \chi_m(\delta)}$, $u = |\mathcal S|\phi_{0}$, and $W(\ell_1, \ell_2) = g(\ell_1 + \ell_2)^{\ell_1} \xi^{\ell_2}$ if $\ell_1 + \ell_2 \geq 2$, $W(\ell_1,\ell_2) = 1$ otherwise. \\
        The functions $L_K$ and $L_{\bar{K}}$ are given by
        $$
            L_K(j) = |K \cap M(j)|, \qquad L_{\bar{K}}(j) = |\bar{K} \cap M(j)|,
        $$
        where $\bar K = \interent{1,T} \setminus K$. Note that $L_K(j) + L_{\bar{K}}(j) = m(j)$.
    \end{proposition}

    \para{Remark. } The bound of the proposition adopts a per-coordinate point of view. The total cost of a choice of $\bm E$ is the initial cost ($\xi^{-(T - |K|)\bar{\delta}} u^{|K|}$) multiplied by the cost of each coordinate ($\prod_{j = 1}^{n}$). The cost $W(L_K(j),L_{\bar{K}}(j))$ of the $j$-th coordinate gathers the costs paid by the rows that contain it: each over-shared row pays $\xi$, and each other row pays $g(\ell_1 + \ell_2)$.

    This per-coordinate point of view is particularly useful because the variables $(X_{i,j})_{\substack{1 \leq i \leq N_1 \\ 1 \leq j \leq n}}$ representing the coefficients of $\bm E$ are negatively associated by Corollary~\ref{corollaty negative association}.

    \sautligne{1}

    \para{Step 5.} \\
    For a fixed $K$, the factor $W(L_K(j),L_{\bar{K}}(j))$ only depends on the variables $(X_{i,j})_{1 \leq i \leq T}$ of the $j$-th column of $\bm E$, so the factors associated with distinct coordinates depend on disjoint sets of variables. Moreover, $W$ is non-negative and non-decreasing, in the sense that if a variable $X_{i,j}$ changes from $0$ to $1$, the value of $W$ cannot decrease (this uses $g \geq 1$, $\xi \geq 1$, and the fact that $g$ is non-decreasing, since $\chi_m(\delta)$ is non-decreasing in $m$). Using the last point of Lemma~\ref{lemma negative association},
    \begin{align}
        \E \left[ \xi^{-(T - |K|)\bar{\delta}} u^{|K|} \prod_{j = 1}^n W(L_K(j),L_{\bar{K}}(j)) \right] & = \xi^{-(T - |K|)\bar{\delta}} u^{|K|} \E \left[\prod_{j = 1}^n W(L_K(j),L_{\bar{K}}(j))\right]     \\
                                                                                                        & \leq \xi^{-(T - |K|)\bar{\delta}} u^{|K|} \prod_{j = 1}^n \E \left[W(L_K(j),L_{\bar{K}}(j))\right],
    \end{align}
    i.e.\ everything works as if these quantities were independent, at the cost of an upper bound instead of an equality. For a given $j \in \interent{1,n}$, the quantities $L_K(j)$ and $L_{\bar{K}}(j)$ only involve the random variables $(X_{i,j})_{1 \leq i \leq T}$, which are mutually independent Bernoulli variables of parameter $\frac{\te}{n}$ (the rows of $\bm E$ being independent). Hence
    $$
        L_K(j) \sim Bin(|K|,\te/n), \qquad L_{\bar{K}}(j) \sim Bin(T - |K|, \te/n)
    $$
    are independent and only depend on $K$ through its size $k = |K|$. In the end, by the transfer formula, the average cost of a coordinate when $|K| = k$ is
    \begin{align}
        \E \left[W(L_K(j),L_{\bar{K}}(j))\right] & = \somme{\substack{\ell_0 \leq k, \, \ell_1 \leq T - k}}{} \binomial{k}{\ell_0} \binomial{T - k}{\ell_1} \gp{\frac{\te}{n}}^{\ell_0 + \ell_1} \gp{1 - \frac{\te }{n}}^{T - \ell_0 - \ell_1} W(\ell_0,\ell_1) \\
                                                 & = 1 + \somme{\substack{\ell_0 \leq k, \, \ell_1 \leq T - k                                                                                                                                                   \\ \ell_0 + \ell_1 \geq 2}}{} \binomial{k}{\ell_0} \binomial{T - k}{\ell_1} \gp{\frac{\te}{n}}^{\ell_0 + \ell_1} \gp{1 - \frac{\te }{n}}^{T - \ell_0 - \ell_1} \\
                                                 & \hspace{6cm} \times \gp{g(\ell_0 + \ell_1)^{\ell_0} \xi^{\ell_1} - 1},
    \end{align}
    where the second equality uses $W = 1$ when $\ell_0 + \ell_1 \leq 1$ and the fact that the probabilities sum to $1$. We denote this quantity by $\gamma_k$. \\
    Taking the expectation of the bound of Proposition~\ref{prop2}, we get
    \begin{align}
        \mathbb E \left[ \prob \gp{\bigcap_{i = 1}^T \mathrm{fail}'_i \,\Big|\, \bm e_1, \dots , \bm e_T}  \right]
         & \leq \somme{K \subset \interent{1,T}}{} \xi^{-(T - |K|)\bar{\delta}} u^{|K|} \prod_{j = 1}^n \E\left[W(L_K(j),L_{\bar{K}}(j))\right] \\
         & = \somme{K \subset \interent{1,T}}{}  \xi^{-(T - |K|)\bar{\delta}} u^{|K|} \gamma_{|K|}^n                                            \\
         & = \somme{k = 0}{T} \binomial{T}{k} \xi^{-(T - k)\bar{\delta}} u^{k} \gamma_{k}^n.
    \end{align}

    In the end, we have proven that for every $1 \leq \bar{\delta} < \te$ and $\xi \geq 1$, the following inequalities hold:
    \begin{align}
        \prob(\mathrm{Fail}) & \leq \binomial{N_1}{T} b^{N_2} \mathbb E \left[ \prob \gp{\bigcap_{i = 1}^T \mathrm{fail}'_i \,\Big|\, \bm e_1, \dots , \bm e_T}  \right] \\
                             & \leq \binomial{N_1}{T} b^{N_2} \somme{k = 0}{T} \binomial{T}{k} \xi^{-(T - k)\bar{\delta}} u^{k} \gamma_{k}^n.
    \end{align}

    which ends the proof.
\end{proof}

\subsubsection{Numerical values}

We instantiate Theorem~\ref{theorem DFR} with the parameter sets of security levels I, III and V. In all cases, the internal code is the Reed-Muller code $\mathrm{RM}(1,7)$ repeated twice, so that $N_2 = 256$ and $|\mathcal S| = 254$. In all three cases, the inner codewords are aligned with the rows of the error matrix. The tangency points are chosen as $\theta(\delta) = \lfloor \delta / d \rfloor$, with $d = 3$, $4$ and $5$ for levels I, III and V respectively.

\begin{table}[h]
    \centering
    \begin{tabular}{|c|c|c|c|c|c|c|c|c|c|c|c|c|}
        \hline
        Level & $\theta(\delta)$           & $\bar\delta$ & $\xi$  & DFR ($log_2$) \\
        \hline
        I     & $\lfloor \delta/3 \rfloor$ & $73$         & $1.65$ & $-128.56$     \\
        III   & $\lfloor \delta/4 \rfloor$ & $73$         & $1.62$ & $-160.13$     \\
        V     & $\lfloor \delta/5 \rfloor$ & $71$         & $1.70$ & $-190.13$     \\
        \hline
    \end{tabular}
    \caption{Parameters used to instantiate Theorem~\ref{theorem DFR}.}
    \label{table DFR parameters}
\end{table}

\section{A search-to-decision reduction for HQC} \label{HQCred}
In HQC \cite{HQC}, a code-based cryptosystem recently selected by NIST for standardisation, the decisional and search security rely on the decisional and search variants of the quasi-cyclic syndrome decoding ($QCSD$) problem. The $QCSD$ problem is a variant of the syndrome decoding problem in which the parity-check matrix has the form $(\bm I_n \; | \; \mathrm{rot}(\bm h))$, where $\mathrm{rot}(\bm h)$ is the circulant matrix generated by $\bm h$. Such codes can be identified with elements of $\ffx/(X^n - 1)$. \\
This additional structure has so far prevented an exact search-to-decision reduction for the $QCSD$ problems. However, following the recent works of Bombar et al. \cite{BC22,BC23,quasiabelian}, the search version of $QCSD$ with many samples can be reduced to its decisional version.

\begin{proposition}[adapted from \cite{BC22}]
    Let $n$ be an odd prime, $f=\mathrm{ord}_n(2)$ and $m=(n-1)/f$. Let $\mathcal{R}_n^{\mathrm{odd}}$ and $\mathcal{R}_n^{\mathrm{even}}$ denote the elements of $\mathcal{R}_n$ of odd and even weight. $\mathrm{DQC}(n,w,\ell)$ asks to distinguish $\ell$ samples $(a_i,\,a_iy+x_i)$, with $a_i$ uniform in $\mathcal{R}_n^{\mathrm{odd}}$ and $x_i,y$ uniform in $\mathcal{R}_n(w)$, from $\ell$ samples $(a_i,u_i)$ with $u_i$ uniform in $\mathcal{R}_n^{\mathrm{even}}$. $\mathrm{SQC}(n,w,N)$ asks to recover $y$ from $N$ such samples. A distinguisher for $\mathrm{Dec}(n,w,\ell)$ with advantage $\varepsilon$ and running time $T$ yields an algorithm solving $\mathrm{Search}(n,w,N)$ with $N=\mathrm{poly}(n,1/\varepsilon)$, in time $O\big((n-1)^4 f^{-3}\varepsilon^{-2}\,2^{f}\,T\big)$, with overwhelming probability, provided $\varepsilon-m2^{-f}$ is non-negligible.
\end{proposition}

\begin{proof}[Proof (sketch)]
    We follow \cite[Theorem~1]{BC22} with $q=2$, $\deg Q=1$, inertia degree $f$ and $r=m$, in the finite ring $\mathcal{R}_n$ as in \cite[Remark~11]{BC22}, the transitive weight-preserving action being given by $X\mapsto X^k$. The reduction to a uniform secret \cite{ACPS} costs $m2^{-f}$, and all steps preserve parity.
\end{proof}

\begin{comment}
    
\begin{theorem}[adapted from \cite{BC22}]
    Let $n$ be an odd prime, $f=\mathrm{ord}_n(2)$ and $m=(n-1)/f$. A distinguisher for $\mathrm{Decisional}\text{-}QCSD(n,w)$ with advantage $\varepsilon$ and running time $T$ yields an algorithm solving $\mathrm{Search}(n,w,N)$ with $N=\mathrm{poly}(n,1/\varepsilon)$ samples, in time $2^{f}\cdot \mathrm{poly}(n)\cdot\varepsilon^{-2}\cdot T$, with overwhelming probability, provided $\varepsilon - m2^{-f}$ is non-negligible.
\end{theorem}

\end{comment}

The cost of the reduction contains the factor $2^f$, so the statement is only meaningful when $f = \mathrm{ord}_n(2)$ is small.

\subsubsection{HQC parameters fitting the reduction. } For every security level, the current HQC parameters take $n$ prime such that $2$ is primitive modulo $n$, so that $X^n-1$ has only two irreducible factors over $\ff$; this avoids potential structural attacks in $\ffx/(X^n - 1)$. In this case $f = n-1$ and the theorem above is void. To make HQC benefit from this search-to-decision reduction, one can instead increase $n$ to the following values, keeping the code and the weights unchanged:

\begin{center}\small
    \begin{tabular}{|l|c|c|c|c|c|c|c|}
        \hline
        Level & $n$ (HQC) & $n_1n_2$ & new $n$ & $f$ & $\lceil n/8\rceil$ (HQC $\to$ new) & pk      & ct       \\
        \hline
        1     & 17669     & 17664    & 23311   & 45  & $2209\to 2914$                     & $+32\%$ & $+16\%$  \\
        \hline
        3     & 35851     & 35840    & 43691   & 34  & $4482\to 5462$                     & $+22\%$ & $+11\%$  \\
        \hline
        5     & 57637     & 57600    & 61681   & 40  & $7205\to 7711$                     & $+7\%$  & $+3.5\%$ \\
        \hline
    \end{tabular}
\end{center}
This costs between $7\%$ and $32\%$ on the public key size, and between $3.5\%$ and $16\%$ on the ciphertext size.

\para{The problem we reduce to. } We stress that this reduction does not relate the decisional $QCSD$ problem to the search $QCSD$ problem itself, but only to a search problem with polynomially many samples, which is easier. It is nevertheless a reduction from a decision problem to a search problem, and as such it provides evidence for the hardness of the decisional $QCSD$ problem.

\para{A theoretical safeguard that may weaken practical security. } The reduction relies on the fact that, when $f$ is small, $\Phi_n=(X^n-1)/(X-1)$ splits into $m=(n-1)/f$ irreducible factors of degree $f$, so that $\ffx/(\Phi_n)$ decomposes, by the Chinese remainder theorem, into $m$ copies of $\mathbb{F}_{2^f}$. This is precisely the structure that the current HQC parameters avoid. A comparable situation already occurred for the Lapin authentication protocol \cite{Lapin}, based on Ring-LPN: one of its instances used a reducible polynomial, and Guo, Johansson and L\"ondahl \cite{reducible} exploited this decomposition to obtain an attack that broke the claimed security level of that instance. Their attack is efficient when the linear code defined by the Chinese remainder map has low minimum distance. Whether a similar approach applies to HQC with the parameters above, where only one or two sparse samples are available instead of many Bernoulli samples, remains to be studied; we are not aware of such an attack, but it cannot be excluded. The search-to-decision reduction should therefore be seen as a theoretical safeguard: it strengthens the foundations of the decisional assumption, but the algebraic structure it requires could open new attack avenues, and could in the end lower the practical security of the scheme.

\section*{AI Disclosure}

During the preparation of this paper, the authors used AI tools (Claude, ChatGPT) to assist with the writing, in order to improve readability, and to optimize a draft of the DFR bound with the alignment property (Section~\ref{DFR}). The proof-of-concept implementation was written by Claude Fable 5.2. All results have been verified by the authors, who take full responsibility for the content of this paper.

\newpage

\let\i\origdotlessi
\bibliographystyle{alpha}
%\bibliography{ref}

\newcommand{\etalchar}[1]{$^{#1}$}

\bigskip

\appendix

\section{Proof of lemmas and proposition}

\subsection{Proof of non independence in the Square-Noise case} \label{non independence}

To see the non-independence property, choose $i,i',j,j'$ four integers and consider $\bm  e_i,\bm  e_{i'},\bm f_j,\bm f_{j'}$ the correponding rows of $\bm E,\bm F$. If all four scalar product
$$
    S1,S2,S3,S4 = \scal{\bm  e_i}{\bm f_j}, \scal{\bm  e_{i'}}{\bm f_j}, \scal{e_{i}}{\bm f_{j'}}, \scal{\bm  e_{i'}}{\bm f_{j'}}
$$
were strictly independant, then
\begin{align}
    \mathbb{E}[(-1)^S] & = \prod_{k = 1}^{4} \mathbb{E}[(-1)^{S_k}] \\
                       & = \mathbb{E}[(-1)^{S_1}]^4                 \\
                       & = {\kappa_{\te,n}(\tf)}^4
\end{align}
with $S = \somme{k = 1}{4} S_k$. But one can see that $S = \scal{\bm  e_i}{\bm f_j + \bm f_{j'}} + \scal{\bm  e_{i'}}{\bm f_j + \bm f_j'}$ and if $\bm f_j,\bm f_{j'}$ are fixed the two variables $\scal{\bm  e_i}{\bm f_j + \bm f_{j'}}, \scal{\bm  e_{i'}}{\bm f_j + \bm f_j'}$ are independant, hence
\begin{align}
    \mathbb{E}[(-1)^S | \bm f_j,\bm f_{j'}] & = \mathbb{E}[(-1)^{\scal{\bm  e_i}{\bm f_j + \bm f_{j'}}} | \bm f_j,\bm f_{j'}] \mathbb{E}[(-1)^{\scal{\bm  e_{i'}}{\bm f_j + \bm f_{j'}}} | \bm f_j,\bm f_{j'}] \\
                                            & = \kappa_{\te,n}(w(\bm f_j + \bm f_{j'}))^2.
\end{align}
By the tower rule
\begin{align}
    \mathbb{E}[(-1)^S] & = \mathbb{E}[\mathbb{E}[(-1)^S | \bm f_j, \bm f_{j'}]]  \\
                       & = \mathbb{E}[\kappa_{\te,n}(w(\bm f_j + \bm f_{j'}))^2]
\end{align}
which is strictly different than $\kappa_{\te,n}(\tf)^4$. \\

\subsection{Proof of the lemmas}

\Tparmin*

\begin{proof}
    The decoding of the Reed-Solomon codeword fails only if there exists a subset $K$ of $T$ inner codewords whose decodings all fail. Hence, by the union bound,
    $$
        \prob(\mathrm{Fail}) \leq \somme{\substack{K \subset \interent{1,N_1} \\ |K| = T}}{} \prob\gp{\bigcap_{i \in K} \mathrm{fail}_i}.
    $$
    Since $\bm e_1 , \dots , \bm e_{N_1}$ are independent and identically distributed, and $\bm F$ is common to all inner codewords, all subsets $K$ of size $T$ have the same probability: $\prob\gp{\bigcap_{i \in K} \mathrm{fail}_i} = \prob\gp{\bigcap_{i = 1}^{T} \mathrm{fail}_i}$, and the result follows.
\end{proof}

\concurrents*

\begin{proof}
    The second point is easily implied by the first one. The first point is proven as follows.

    Assume that the internal decoder is a maximum-likelihood (i.e.\ minimum-distance) decoder, a tie being counted as a failure. If decoding fails, there exists a codeword $\bm c' \neq \bm c$ such that $d(\bm c + \bm x, \bm c') \leq d(\bm c + \bm x, \bm c)$. Let $A = \mathrm{supp}(\bm c + \bm c')$. Outside $A$, both distances count the same positions; on $A$, the first one counts the positions of $A$ outside $\mathrm{supp}(\bm x)$. Hence $|A| - |\mathrm{supp}(\bm x) \cap A| \leq |\mathrm{supp}(\bm x) \cap A|$, i.e.\ $|\mathrm{supp}(\bm x) \cap A| \geq \frac{|A|}{2}$. The nonzero codewords of the repeated Reed-Muller code have weight $\frac{N_2}{2}$ or $N_2$. If $|A| = \frac{N_2}{2}$, take $S = A$. Otherwise, $A$ is the full support and $|\mathrm{supp}(\bm x)| \geq \frac{N_2}{2}$; take any $S_0 \in \mathcal S$: its complement is also in $\mathcal S$ (the all-one word is a codeword), and since $|\mathrm{supp}(\bm x) \cap S_0| + |\mathrm{supp}(\bm x) \setminus S_0| \geq \frac{N_2}{2}$, one of $S_0$ and its complement satisfies the claim.
\end{proof}

\Bernoulli*

\begin{proof}
    The event $\bigcap_{i = 1}^{T} \mathrm{fail}_i$ only involves $\bm e_1, \dots , \bm e_T$ and the columns $\{ \bm{cf}_j ,\; j \in \bigcup_{i = 1}^T \mathrm{supp}(\bm e_i)\}$. Fix $\bm e_1, \dots , \bm e_T$. Since $\bigcup_{i = 1}^T \mathrm{supp}(\bm e_i)$ has size at most $T \te$, let $\mathcal{D}$ be an arbitrary set of column indices of size $T \te$ that contains it (this requires $T\te \leq n$). Given a vector $\bm z \in \ff^{n}$, denote by $\bm z_{\mathcal D}$ its restriction to $\mathcal D$. When $\bm F$ is drawn as in the scheme, the restriction $\bm f_{\mathcal D}$ of a given row of $\bm F$ is equal to a given pattern $\bm z_{\mathcal D}$ of weight $a$ with probability $\binomial{n - T\te}{\tf - a} / \binomial{n}{\tf}$: the $a$ ones of $\bm f$ inside $\mathcal D$ are fixed, and its $\tf - a$ other ones are chosen outside $\mathcal D$. When $\bm F$ is drawn as $Ber(\frac{\tf}{n})^{\otimes N_2 \times n}$, this probability is $\gp{\frac{\tf}{n}}^a \gp{1 - \frac{\tf}{n}}^{T \te - a}$. Hence, under the distribution of the scheme, the restriction of a row of $\bm F$ is at most $b$ times more likely to be equal to any given pattern than under the Bernoulli distribution. Since the $N_2$ rows of $\bm F$ are independent under both distributions, any given restriction $\bm F_{\mathcal D}$ is at most $b^{N_2}$ times more likely under the distribution of the scheme. Summing over the restrictions $\bm F_{\mathcal D}$ that realize the event gives the result.
\end{proof}

\flip*

\begin{proof}
    Write $p = p_\delta$, $s = \frac{N_2}{2}$ and $k = \frac{N_2}{4}$. Since $0 < \frac{\tf}{n} \leq \frac{1}{2}$ and $\te - \delta \geq 1$, we have $0 < p \leq \frac{1}{2}$, so all the probabilities below are positive.

    \emph{Isolating one position.} Let $0 \leq \alpha \leq s - 1$. Isolate one non-flipped position of $S$, and let $Y_\alpha \sim Bin(s - 1 - \alpha, p) + Bin(\alpha, 1 - p)$ be the number of errors on the $s - 1$ other positions, with $\tau_\alpha = \prob(Y_\alpha \geq k)$ and $\pi_\alpha = \prob(Y_\alpha = k - 1)$. Depending on whether the isolated position is flipped or not, it is erroneous with probability $1-p$ or $p$, hence
    $$
        \phi_\delta(\alpha) = \tau_\alpha + p\,\pi_\alpha, \qquad \phi_\delta(\alpha + 1) = \tau_\alpha + (1 - p)\,\pi_\alpha.
    $$
    Thus $\phi_\delta(\alpha + 1) \geq \phi_\delta(\alpha)$, which gives $r_\delta \geq 1$, and $\frac{\phi_\delta(\alpha+1)}{\phi_\delta(\alpha)} = h\gp{\frac{\pi_\alpha}{\tau_\alpha}}$ with $h(x) = \frac{1 + (1-p)x}{1 + px}$, which is non-decreasing since $h'(x) = \frac{1 - 2p}{(1 + px)^2} \geq 0$. It remains to show that $\frac{\pi_\alpha}{\tau_\alpha}$ is non-increasing in $\alpha$.

    \emph{Comparing $Y_\alpha$ and $Y_{\alpha+1}$.} Let $0 \leq \alpha \leq s - 2$. Write $Y_\alpha = U + B$ and $Y_{\alpha+1} = U + B'$, where $U$ is the number of errors on the $s - 2$ common positions, and $B \sim Ber(p)$, $B' \sim Ber(1-p)$ are independent of $U$. Denoting by $\mu$ the distribution of $U$ and by $f_\alpha, f_{\alpha+1}$ those of $Y_\alpha, Y_{\alpha+1}$,
    $$
        f_\alpha(\ell) = (1 - p)\,\mu(\ell) + p\,\mu(\ell - 1), \qquad f_{\alpha+1}(\ell) = p\,\mu(\ell) + (1 - p)\,\mu(\ell - 1).
    $$
    As a sum of independent Bernoulli variables, $U$ has a log-concave distribution (a convolution of log-concave sequences is log-concave), i.e.\ $\lambda(\ell) = \frac{\mu(\ell - 1)}{\mu(\ell)}$ is non-decreasing in $\ell$ (with $\lambda(\ell) = +\infty$ when $\mu(\ell) = 0 < \mu(\ell-1)$). Therefore
    $$
        \frac{f_{\alpha+1}(\ell)}{f_\alpha(\ell)} = \frac{p + (1 - p)\,\lambda(\ell)}{(1 - p) + p\,\lambda(\ell)}
    $$
    is non-decreasing in $\ell$, because $y \mapsto \frac{p + (1-p)y}{(1-p) + py}$ is non-decreasing for $p \leq \frac{1}{2}$. In particular, for every $\ell \geq k$, $\frac{f_{\alpha+1}(\ell)}{f_{\alpha+1}(k-1)} \geq \frac{f_\alpha(\ell)}{f_\alpha(k-1)}$, and summing over $\ell \geq k$ gives $\frac{\tau_{\alpha+1}}{\pi_{\alpha+1}} \geq \frac{\tau_\alpha}{\pi_\alpha}$.

    \emph{Conclusion.} Write $\varrho_\beta = \frac{\phi_\delta(\beta+1)}{\phi_\delta(\beta)}$ for $0 \leq \beta < s$. We have shown that $(\varrho_\beta)$ is non-increasing and that $\varrho_\beta \geq 1$. Hence $r_{\delta,\eta} = \varrho_\eta \geq 1$ and $\Phi_{\delta,\eta} \leq \phi_\delta(\eta) \leq 1$. If $\alpha \geq \eta$, then $\phi_\delta(\alpha) = \phi_\delta(\eta) \prod_{\beta = \eta}^{\alpha - 1} \varrho_\beta \leq \phi_\delta(\eta)\, \varrho_\eta^{\alpha - \eta}$, since $\varrho_\beta \leq \varrho_\eta$ for $\beta \geq \eta$. If $\alpha < \eta$, then $\phi_\delta(\eta) = \phi_\delta(\alpha) \prod_{\beta = \alpha}^{\eta - 1} \varrho_\beta \geq \phi_\delta(\alpha)\, \varrho_\eta^{\eta - \alpha}$, since $\varrho_\beta \geq \varrho_\eta$ for $\beta < \eta$. In both cases, $\phi_\delta(\alpha) \leq \phi_\delta(\eta)\, r_{\delta,\eta}^{\alpha - \eta} = \Phi_{\delta,\eta}\, r_{\delta,\eta}^{\alpha}$. Finally, $\phi_\delta(\alpha) \leq 1$ since it is a probability, which gives the minimum.
\end{proof}

\subsection{Proof of the propositions}

\begin{proof}[Proof of Proposition~\ref{moment}]
    The goal is to show that for all $k = 1,2,3$ the equality $\mathbb E[W^k] = \mathbb{E}[B^k]$ holds. \\
    Let $\Omega = \{ (i,j) , i \in \interent{1,N_1} \, j \in \interent{1,N_2} \}$, then
    \begin{align}
        \mathbb{E}[W^k] & = \somme{(\omega_1,\dots,\omega_k) \in \Omega^k}{} \mathbb{E}[X_{\omega_1} \dots X_{\omega_k}] \\
                        & = \somme{|S| \leq k}{} \mathbb{E}[\prod_{\omega \in S}^{} X_{\omega}]
    \end{align}
    where the last equality holds because for all $\omega \in \Omega$, $X_{\omega}^2 = X_{\omega}$. \\
    We define a position $\omega \in \Omega$ to be lonely in $S$ if
    \begin{itemize}
        \item $\omega \in S$
        \item $\omega = (i,j)$ is either the only position in $S$ of the form $(i,y)$ or the only position in $S$ of the form $(x,j)$.
    \end{itemize}

    Suppose that $\alpha = (i,j)$ is lonely in $S$, being the only position of the form $(i,y)$ in $S$. By the tower rule, we have

    \begin{align}
        \mathbb{E}[\prod_{\omega \in S}^{} X_{\omega}] & = \mathbb{E}_{(\bm e_x, \bm f_y)_{x \not = i}}[\mathbb{E}_{\bm e_i}[X_{\alpha}\prod_{\omega \in S \backslash \{\alpha \}}^{} X_{\omega} | \bm e_x, \bm f_y, x \not = i] ] \\
                                                       & = \mathbb{E}_{\bm e_x, \bm f_y, x \not = i}[\prod_{\omega \in S \backslash \{\alpha \}}^{} X_{\omega} \mathbb{E}_{\bm e_i}[X_{\alpha} |\bm f_j] ]                         \\
                                                       & = \mathbb{E}_{\bm e_x, \bm f_y, x \not = i}[\prod_{\omega \in S \backslash \{\alpha \}}^{} X_{\omega} p]                                                                  \\
                                                       & = p \mathbb{E}[\prod_{\omega \in S \backslash \{\alpha \}}^{} X_{\omega}]
    \end{align}
    i.e.\ a lonely position in $S$ is independent of all other positions in $S$.

    \sautligne{1}

    One can easily see that all sets $S$ of size $|S| \leq 3$ only contain lonely positions; hence the above result allows us to recursively compute $\mathbb{E}[W^k]$ for all $k = 1,2,3$.

    Writing $B = \somme{r = 1}{N_1N_2} Y_r$ with $Y_r$ i.i.d.\ Bernoulli variables of parameter $p$, and since the $Y_r$ are independent with $\mathbb{E}[Y_r] = p$, the computation of $\mathbb{B^k}$ can be done with exactly the same algorithm as $\mathbb{E}[W^k]$ for all $k = 1,2,3$; hence the two quantities are equal for all such $k$.
\end{proof}

\begin{proof}[Proof of Proposition~\ref{prop1}]
    Let $\sigma \in \mathcal S^T$.

    For $j \in \Delta$, denote by $\mathbb E_{\bm{cf}_j}$ the expectation over the choice of $\bm{cf}_j$. \\
    First, reordering the products, the right-hand side of~\eqref{eq:all-fixed} is equal to
    $$
        \prod_{i \in H}^{} \Phi^*_{\delta_i} \prod_{j \in \Delta} \prod_{i \in M(j)\cap H}^{}  \min\gp{(r^*_{\delta_i})^{a_{i,j}(\sigma_i)}, \frac{1}{\Phi^*_{\delta_i}}}.
    $$
    The $\Phi^*_{\delta_i}$ do not depend on $(\bm{cf}_j)_{j \in \Delta}$, each $a_{i,j}(\sigma_i)$ only depends on $\bm{cf}_j$, and the columns $\bm{cf}_j$ are independent, so the expectation of the product over $j$ is the product of the expectations. For a fixed $j$, the $|M(j) \cap H| \leq m(j)$ factors all depend on the same column $\bm{cf}_j$; Hölder's inequality, together with the monotonicity of $L^p$ norms, gives
    \begin{align}
         & \mathbb E \left[ \prod_{i \in H}^{} \Phi^*_{\delta_i}  \prod_{j \in \Delta_i} \min\gp{(r^*_{\delta_i})^{a_{i,j}(\sigma_i)}, \frac{1}{\Phi^*_{\delta_i}}} \right]                                                                           \\
         & \quad = \prod_{i \in H}^{} \Phi^*_{\delta_i} \prod_{j \in \Delta}^{} \mathbb E_{\bm{cf}_j} \left[ \prod_{i \in M(j)\cap H}^{}  \min\gp{(r^*_{\delta_i})^{a_{i,j}(\sigma_i)}, \frac{1}{\Phi^*_{\delta_i}}} \right]                             \\
         & \quad \leq \prod_{i \in H}^{} \Phi^*_{\delta_i} \prod_{j \in \Delta}^{} \prod_{i \in M(j)\cap H}^{} \mathbb E_{\bm{cf}_j} \left[   \min\gp{(r^*_{\delta_i})^{a_{i,j}(\sigma_i)}, \frac{1}{\Phi^*_{\delta_i}}}^{m(j)} \right]^{\frac{1}{m(j)}} \\
         & \quad = \prod_{i \in H}^{} \Phi^*_{\delta_i} \prod_{j \in \Delta_i}\mathbb E_{\bm{cf}_j} \left[   \min\gp{(r^*_{\delta_i})^{a_{i,j}(\sigma_i)}, \frac{1}{\Phi^*_{\delta_i}}}^{m(j)} \right]^{\frac{1}{m(j)}}. \label{rephrase}
    \end{align}
    Since $a_{i,j}(\sigma_i)$ follows a binomial distribution of parameters $(|\sigma_i|,\frac{\tf}{n}) = (\frac{N_2}{2},\frac{\tf}{n})$, regardless of $\sigma_i$, one can rewrite~\eqref{rephrase} as
    $$
        \eqref{rephrase} = \prod_{i \in H}^{} \Phi^*_{\delta_i} \prod_{j \in \Delta_i} \chi_{m(j)}(\delta_i)
    $$
    which no longer depends on $\sigma$.

    In the end, by Lemma~\ref{Concurrents} and the union bound over $\sigma \in \mathcal S^H$, then by averaging~\eqref{eq:all-fixed} over $(\bm{cf}_j)_{j \in \Delta}$, we obtain
    \begin{align}
        \prob \gp{\bigcap_{i \in H} \mathrm{fail}'_i \,\Big|\, \bm e_1, \dots , \bm e_T} & \leq   \somme{\sigma \in \mathcal S^H}{} \prob \gp{\bigcap_{i \in H} \left [|\mathrm{supp}(\bm e_i \ft) \cap \sigma_i| \geq \frac{N_2}{4}\right ] \,\Big|\, \bm e_1, \dots , \bm e_T} \\
                                                                                         & \leq |\mathcal S|^{|H|} \prod_{i \in H}^{} \Phi^*_{\delta_i} \prod_{j \in \Delta_i} \chi_{m(j)}(\delta_i),
    \end{align}
    which is~\eqref{eq:H-bound}.

\end{proof}

% PREUVE DE LA DEUXIEME PROP
\begin{proof}[Proof of Proposition~\ref{prop2}]
    \begin{align}
        \prob \gp{\bigcap_{i = 1}^T \mathrm{fail}'_i \,\Big|\, \bm e_1, \dots , \bm e_T} & = \somme{K \subset \interent{1,T}}{}\indicatrice{H = K} \prob \gp{\bigcap_{i = 1}^T \mathrm{fail}'_i \,\Big|\, \bm e_1, \dots , \bm e_T}                                          \\
                                                                                         & \leq \somme{K \subset \interent{1,T}}{}\indicatrice{H = K} \prob \gp{\bigcap_{i \in K} \mathrm{fail}'_i \,\Big|\, \bm e_1, \dots , \bm e_T}                                       \\
                                                                                         & \leq \somme{K \subset \interent{1,T}}{}\indicatrice{H = K} |\mathcal S|^{|K|} \prod_{i \in K}^{} \Phi^*_{\delta_i} \prod_{j \in \Delta_i} \chi_{m(j)}(\delta_i), \label{plugging}
    \end{align}
    where the last inequality applies~\eqref{eq:H-bound} to the rows of $K$, which satisfy $\delta_i \leq \bar{\delta} < \te$ on the event $H = K$.

    The indicator cannot simply be bounded by $1$: it carries the information that the rows outside $K$ are highly correlated, which is a rare event. We bound it pointwise: $\indicatrice{H = K} \leq \prod_{i \not \in K}^{} \indicatrice{i \not \in H}$, and, since $i \notin H$ means $\delta_i > \bar{\delta}$, for any $\xi \geq 1$ we have $\indicatrice{i \not \in H} \leq \xi^{\delta_i - \bar{\delta}}$ (Chernoff-like bound). In the end
    $$
        \indicatrice{H = K} \leq \prod_{i \not \in K}^{} \xi^{\delta_i - \bar{\delta}}
    $$
    and
    $$
        \indicatrice{H = K} |\mathcal S|^{|K|} \prod_{i \in K}^{} \Phi^*_{\delta_i} \prod_{j \in \Delta_i} \chi_{m(j)}(\delta_i) \leq \prod_{i \not \in K}^{} \xi^{\delta_i - \bar{\delta}} \prod_{i \in K}^{} |\mathcal S|\Phi^*_{\delta_i} \prod_{j \in \Delta_i} \chi_{m(j)}(\delta_i),
    $$
    where the two regimes $\delta_i \leq \bar{\delta}$ and $\delta_i > \bar{\delta}$ are clearly distinguished.

    \sautligne{1}

    \para{Regime 1 ($\delta_i \leq \bar{\delta}$). } As said earlier, in this regime we can get rid of the dependency on $\delta$ by bounding the cost of each row by the maximal possible cost. The cost of the $i$-th row is $|\mathcal S|\Phi^*_{\delta_i} \prod_{j \in \Delta_i} \chi_{m(j)}(\delta_i)$, which is at most $u  \prod_{j \in \Delta_i} g(m(j))$, where
    $$
        u = |\mathcal S|\phi_{0}, \qquad g(m) = \max\gp{1, \; \underset{1 \leq \delta \leq \bar{\delta}}{\max} \gp{\frac{\Phi^*_{\delta}}{\phi_0}}^{1/\delta} \chi_m(\delta)}.
    $$
    Indeed, $|\mathcal S|\Phi^*_{\delta_i} = u \, \frac{\Phi^*_{\delta_i}}{\phi_0}$ and, when $\delta_i \geq 1$, $\frac{\Phi^*_{\delta_i}}{\phi_0} = \prod_{j \in \Delta_i} \gp{\frac{\Phi^*_{\delta_i}}{\phi_0}}^{1/\delta_i}$ since $|\Delta_i| = \delta_i$ (when $\delta_i = 0$, the cost is exactly $u$, since $\theta(0) = 0$ gives $\Phi^*_0 = \phi_0$). This bound no longer depends on $\delta_i$. It can be understood as follows: the cost of a row is at most the cost of a truly independent row multiplied by the maximal cost of each of its shared coordinates.
    \sautligne{1}

    \para{Regime 2 ($\delta_i > \bar{\delta}$). } In this regime, we have already established that a row costs $\xi^{\delta_i - \bar{\delta}} = \xi^{- \bar{\delta}} \prod_{j \in \Delta_i}^{} \xi$.

    \sautligne{1}

    Finally,
    \begin{align}
        \indicatrice{H = K} |\mathcal S|^{|K|} \prod_{i \in K}^{} \Phi^*_{\delta_i} \prod_{j \in \Delta_i} \chi_{m(j)}(\delta_i)
         & \leq \xi^{-(T - |K|) \bar{\delta}}u^{|K|} \gp{\prod_{i \not \in K}^{} \prod_{j \in \Delta_i}^{} \xi} \gp{\prod_{i \in K}^{} \prod_{j \in \Delta_i} g(m(j))} \\
         & = \xi^{-(T - |K|)\bar{\delta}} u^{|K|} \prod_{j \in \Delta} W(L_K(j),L_{\bar{K}}(j)),
    \end{align}
    where $L_K(j) = |K \cap M(j)|$, $L_{\bar{K}}(j) = |\bar{K} \cap M(j)|$ and $W(\ell_1, \ell_2) = g(\ell_1 + \ell_2)^{\ell_1} \xi^{\ell_2}$ for $\ell_1 + \ell_2 \geq 2$. \\
    We extend the definition of $W$ by $W(\ell_1, \ell_2) = 1$ if $\ell_1 + \ell_2 \leq 1$, i.e.\ a coordinate contained in at most one row has a neutral cost, which is consistent with the rest of the analysis. With this extension,
    $$
        \prod_{j \in \Delta} W(L_K(j),L_{\bar{K}}(j)) = \prod_{j = 1}^{n} W(L_K(j),L_{\bar{K}}(j))
    $$
    which ends the proof.
\end{proof}
\label{proofs}

\end{document}